\documentclass[
 reprint,
superscriptaddress,
 amsmath,amssymb,
 aps,
pra,
longbibliography
]{revtex4-1}

\usepackage{graphicx}
\usepackage{epsfig}
\usepackage{float}
\usepackage{lipsum}
\usepackage[margin=2cm,includefoot]{geometry}
\usepackage[colorlinks, linkcolor=black]{hyperref}
\usepackage[english]{babel}
\usepackage{fancyhdr}
\usepackage{subfiles}
\usepackage{amsthm}
\usepackage{amsfonts}
\usepackage{braket}
\usepackage{endnotes}
\usepackage{physics}
\usepackage{blindtext}
\usepackage{multirow}
\usepackage{array}
\usepackage{tabularx}
\usepackage{cleveref}
\usepackage{amssymb}

\newcommand{\mycomment}[1]{}

\begin{document}

\title{Two-dimensional spatial discrimination of two configurations of pairs of weak incoherent sources}

\author{Salvatore Muratore}
\email{salvatore.muratore@port.ac.uk}
\thanks{corresponding author}
\affiliation{School of Mathematics and Physics, University of Portsmouth, Portsmouth PO1 3QL, UK}
\affiliation{Quantum Science and Technology Hub, University of Portsmouth, Portsmouth P01 3QL, UK}

\author{Vincenzo Tamma}
\email{vincenzo.tamma@port.ac.uk}
\affiliation{School of Mathematics and Physics, University of Portsmouth, Portsmouth PO1 3QL, UK}
\affiliation{Quantum Science and Technology Hub, University of Portsmouth, Portsmouth P01 3QL, UK}
\affiliation{Institute of Cosmology and Gravitation, University of Portsmouth, Portsmouth PO1 3FX, UK}

\date{\today}

\begin{abstract}

Estimating the separation between closely spaced incoherent sources in the sub-diffraction regime has long been considered a fundamental challenge, but quantum metrology has shown that the Rayleigh limit does not represent a fundamental limitation. More recently, attention has shifted toward the problem of discriminating between different configurations of incoherent sources, where the goal is not to estimate a parameter but to identify the configuration of the system. Here, we first evaluate the fidelity between the quantum states associated with two-dimensional configurations of two weak incoherent sources, obtaining an upper bound on the ultimate discrimination performance. We then investigate two methods, conventional direct imaging with finite-resolution detectors and a momentum-resolved quantum interference scheme based on the interference at a beam splitter between a photon emitted by one of two weak incoherent sources and an independent reference photon, followed by momentum-resolved detection at the output. We show that for indistinguishable photons, in the sub-diffraction regime, in the case of small displacements, the momentum-resolved quantum interference scheme achieves a discrimination performance that differs from the ultimate quantum bound only by a constant factor, independently of the separation between the sources, while direct imaging provides an advantage in complementary parameter regimes. In the case of partially distinguishable photons, we find that this complementary behavior still remains. Our results demonstrate that momentum-resolved two-photon quantum interference, in conjunction with direct imaging, provides a practical route toward quantum-enabled discrimination of closely spaced incoherent optical sources, as well as the tracking of small relative displacements and the detection of possible misalignments in optical systems.

\end{abstract}

\maketitle

\section{Introduction}

For a long time, it was believed that estimating the separation between two nearby incoherent sources was fundamentally impossible. The Rayleigh criterion states that when the separation between two incoherent sources becomes comparable to or smaller than the width of the optical field, their intensity profiles strongly overlap, causing a drop in precision when direct imaging is employed~\cite{BornWolf1999}. However, the ability to resolve close sources is of central importance in many applications, including astronomy~\cite{Sandler1994}, and biomedical imaging and nanoscopy~\cite{Sahl2017, Khater2020}.
More recently, it has been shown that this apparent limitation is not fundamental, but rather originates from the use of direct imaging itself. In particular, through quantum estimation theory~\cite{Cramer1999}, and quantum Fisher information, it has been demonstrated that the ultimate precision achievable in estimating the separation between two incoherent sources remains finite independently of the distance between them, even in the sub-Rayleigh regime~\cite{Tsang2016}. This result triggered significant interest in the development of alternative measurement strategies capable of overcoming the limitations of conventional imaging and approaching the ultimate quantum limit.

In the last decade, one of the most studied techniques has been spatial mode demultiplexing (SPADE) introduced by Tsang \emph{et al}.~\cite{Tsang2016}. SPADE consists in the projection of the incoming optical field onto a suitable basis of orthogonal spatial modes, which allows the extraction of information from the phase of the field, which is not accessible in intensity measurements. 
Beyond parameter estimation, SPADE has also been applied in quantum hypothesis testing and binary discrimination, where the goal is not estimating a parameter but rather to distinguish between two possible configurations of a system~\cite{chernoff1952measure,audenaert2007discriminating, lu2018quantum}. 
Despite the remarkable results achieved by spatial-mode-based techniques, their experimental implementation remains challenging. In general, the required mode decomposition depends explicitly on the detailed structure of the incoming optical field and on the precise form of the incoming wavepacket. As a consequence, imperfections in the demultiplexing process, fabrication defects and mode mismatch can introduce crosstalk effects that degrade the performance~\cite{Tsang2016, Paur2016, Linowski2023, Santamaria2023,Santamaria2024}, especially in realistic experimental scenarios where the optical response is not perfectly known or controlled, as far as to make it not much different than guessing the configuration of the system with a fifty percent probability~\cite{schlichtholz2024practical}.

These limitations motivate the search for alternative techniques that do not suffer from the same experimental drawbacks.
A promising route in this direction is provided by the recent developments in two-photon quantum interference, which have already led to important applications in quantum imaging and sensing. At the heart of this approach we find the notorious Hong-Ou-Mandel quantum interference effect~\cite{Hong1987,Shih1988, PhysRevA.91.013830, article,Lyons2018,Harnchaiwat2020,Sgobba2023}. If two identical photons were to impinge on the two input ports of a balanced beam splitter, we would always see them bunching together in one output port. On the opposite, when the two photons exhibit even a small degree of distinguishability then we could measure a coincidence event with a non zero probability.
Recently, multi-photon interference protocols combined with inner variable sampling~\cite{legero2003time,legero2004quantum, tamma2014multiboson, tamma2015multiboson, laibacher2018symmetries}, first explored in the framework of quantum computational complexity~\cite{tamma2014multiboson, PhysRevLett.115.243605, wang2018experimental}, have been applied to quantum sensing and metrology, where they have been shown to enable optimal estimation of temporal delays~\cite{Triggiani2023}, transverse displacements~\cite{Triggiani2024}, and frequency shifts~\cite{Maggio2025}, as well as multiparameter estimation of quantities such as the state of photonic qubits~\cite{Maggio_2025}, 3-D localization in space and time~\cite{Maggio2026}, and 3-D photonic momenta~\cite{maggio2026quantumlimitedestimationdifferencephotonic}. Several of these approaches have also been experimentally demonstrated~\cite{wv2d-5z4g, Sgobba_2026, npy3-mzrl,6xy6-c2yd}. Moreover, these protocols have been extended to weak incoherent sources, enabling superresolution in the estimation of both spatial separations~\cite{PhysRevApplied.23.054033} and temporal delays~\cite{muratore2026time}.
Although parameter estimation for incoherent sources has been extensively studied, the complementary problem of determining effectively the source configuration among two different possibilities is still largely terra incognita. In particular, one can
associate the first hypothesis with a nominal or initial
configuration and the second with a possible alternative,
asking whether the system is still in its expected
configuration or has undergone a change without the need of high precision multi-parameter estimation. Such a decision requires discriminating between the corresponding hypotheses and quantifying the probability of an incorrect decision. This problem is
particularly relevant for tracking changes in the spatial
configuration of incoherent sources and for detecting
possible misalignments in optical systems.

In this context, quantum hypothesis testing provides an essential framework for determining the ultimate limit of discrimination between possible configurations and for assessing the performance of a specific measurement method. In particular, the quantum Chernoff bound quantifies the ultimate asymptotic rate at which the probability of a discrimination error can decrease, while the classical Chernoff exponent associated with a given measurement quantifies the discrimination performance achievable with that specific strategy~\cite{chernoff1952measure,audenaert2007discriminating,hayashi2008quantum}. Comparing these quantities therefore allows us to assess how closely a given measurement strategy approaches the ultimate quantum limit.
In this context, quantum hypothesis testing provides an essential framework for determining the ultimate limit of discrimination between possible configurations, quantified by the quantum Chernoff bound, and for studying the performance of different measurement schemes, quantified by the corresponding classical Chernoff exponents~\cite{chernoff1952measure,audenaert2007discriminating,hayashi2008quantum}. Recently, this framework has been extended to optical imaging problems, showing how it is possible to surpass the limits imposed by conventional imaging in the discrimination of incoherent sources in the subdiffraction regime~\cite{lu2018quantum,schlichtholz2024practical}.
Several strategies for the discrimination of incoherent sources have been investigated. Approaches based on direct imaging are limited by the overlap of the wavepackets in the subdiffraction regime. Techniques based on mode decomposition, such as SPADE, generally require an accurate matching between the incoming optical field and the selected modes, making them sensitive to imperfections in realistic experimental implementations~\cite{Tsang2016,Paur2016,Santamaria2023,Linowski2023,schlichtholz2024practical}. These limitations motivate the investigation of alternative approaches capable of avoiding such drawbacks.

In this paper, we address the problem of binary discrimination between two two-dimensional configurations of two weak incoherent thermal sources.
We consider two weak incoherent sources as the simplest multiple source setting to study discrimination between different spatial configurations. Unlike single-source localization, this problem gives the opportunity to study how the changes in the relative separation of the sources and displacements of the overall centroid affect the discrimination performance.
We first determine, in section~\ref{section1}, the general expression of the fidelity in discriminating between two arbitrary configurations of pair of sources, obtaining an upper bound on the quantum Chernoff exponent characterizing the ultimate discrimination performance. We then obtain, in section~\ref{section6}, an expression of such fidelity in the regime of small relative displacements, depending on the relative separations and relative centroids in the two configurations, relevant for tracking sources and detecting possible misalignments of the system. In sections~\ref{section4} and~\ref{section5}, we calculate the Chernoff exponent for two different measurement strategies, and in sections~\ref{section6} and~\ref{section7} we compare them with respect to the quantum limit, studying their dependence on the two configurations. The first technique is a momentum-resolved quantum interference based discrimination scheme involving a photon emitted by one of the transversally displaced thermal sources and an independent reference photon, while the second is conventional direct imaging with finite-resolution detectors. In the former, the two photons interfere at a balanced beam splitter and are subsequently detected at the output ports in the far field using two momentum resolving detectors, registering both bunching and antibunching events. The resulting interference pattern gives rise to quantum beats containing information about the spatial configuration of the sources, which can be retrieved for the discrimination task through a limited number of sampling measurements. Remarkably, in section~\ref{section6} we demonstrate that in the limit of small relative displacements the Chernoff bound for two-photon interference and the fidelity both show the same dependence on the variation of the separation between the sources.
Finally, in section~\ref{section7} we determine the regimes in which the two sources have an advantage one over the other, based on the differences in the separation and the centroid of the two configurations.
Unlike SPADE-based approaches, the momentum-resolved protocol does not require additional optical elements to spatially demultiplex the incoming thermal field and does not rely on a specific decomposition of the spatial wavepacket, thus avoiding limitations associated with mode sorting imperfections and optical crosstalk. Furthermore, we show that, for indistinguishable photons at the detectors, the momentum-resolved quantum interference scheme achieves a sub-Rayleigh discrimination performance equal to the quantum bound up to a constant factor, independently of the separation between the sources. We compare such a technique, in both the case of indistinguishable and distinguishable photons, with finite-resolution direct imaging, identifying the parameter regimes in which each technique performs better than the other. These features make momentum-resolved quantum interference a promising tool in sub-Rayleigh source discrimination, where it could be necessary to keep track of small relative displacements of the sources, caused, for example, by the motion of astronomical bodies or forces acting on microscopic objects, or to verify possible misalignments of the optical system.

\section{Spatial discrimination problem}
\label{section1}
\begin{figure}
\includegraphics[width=1\columnwidth]{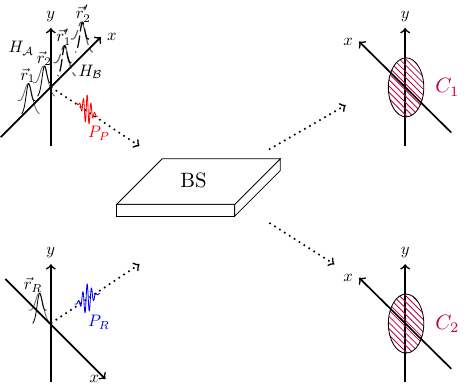}
\caption{Two-photon interferometer. The weak incoherent sources can either be in configuration $H_{\mathcal{A}}$ or $H_{\mathcal{B}}$. A probe photon coming from the incoherent sources, $P_{P}$, interferes with a photon coming from a reference source, $P_{R}$. The possible outputs depend on the momentum of the detected photons and if they bunch on the same camera or antibunch on different cameras. With this scheme we are able to discriminate between the two configurations in the sub-Rayleigh regime.}
\label{fig:setup}
\end{figure}

As shown in Fig.~\ref{fig:setup}, we consider the problem of discriminating two different two-dimensional configurations, hypotheses $H_{\mathcal{A}}$ and $H_{\mathcal{B}}$, of two weak incoherent thermal sources emitting quasimonochromatic photons with wavenumber $K_{0}$. In the weak source regime, the density operator describing the state can be written as~\cite{Tsang2016}
\begin{equation}
\hat{\rho}
=
(1-\varepsilon)\hat{\rho}_{0}
+
\varepsilon\hat{\rho}_{1}
+
o(\varepsilon^{2}),
\label{eq:general-state}
\end{equation}
where $\varepsilon\ll1$ is the average number of photons arriving at the detector during the detection window, $\hat{\rho}_{0}=\ketbra{\mathrm{vac}}{\mathrm{vac}}$ is the vacuum contribution, and $o(\varepsilon^{2})$ contains negligible higher photon number terms. The single-photon contribution
\begin{equation}
\begin{aligned}
\hat{\rho}_{1}
&=
\frac12
\left(
\ketbra{\psi_{1}}{\psi_{1}}
+
\ketbra{\psi_{2}}{\psi_{2}}
\right),\\
\end{aligned}
\end{equation}
is given by the incoherent sum of two single-photon states
\begin{equation}
\begin{aligned}
\ket{\psi_i}
&=
\int_{\mathbb{R}^{2}}
\dd^{2}\vec{r}\,
\psi(\vec{r}-\vec{r}_{i})
\hat{a}^{\dagger}_{P}(\vec{r})
\ket{\mathrm{vac}},
\quad \text{with}\,\, i=1,2,
\end{aligned}
\label{eq:single-photon}
\end{equation}
where $\psi(\vec{r}-\vec{r}_{i})$ is the spatial wavepacket associated with the source centered at position $\vec{r}_{i}=(x_{i},y_{i})$, and $\hat{a}^{\dagger}_{P}(\vec{r})$ is the bosonic creation operator associated with a probe photon at position $\vec{r}=(x,y)$. Since the spatial wavepackets corresponding to the two sources overlap, the states are in general not orthogonal, $\langle\psi_{1}|\psi_{2}\rangle\neq0$.
We define the density operator associated with hypothesis $H_{\mathcal{A}}$, in which the two sources are centered at positions
\[
\left\{
\vec{r}_{1},\vec{r}_{2}
\right\}
=
\left\{
(x_{1},y_{1}),
(x_{2},y_{2})
\right\},
\]
as
\begin{equation}
\hat{\rho}_{\mathcal{A}}
=
\frac12
\left(
\ketbra{\psi_{1}}{\psi_{1}}
+
\ketbra{\psi_{2}}{\psi_{2}}
\right).
\label{eq:Hypotheses1}
\end{equation}

Similarly, for hypothesis $H_{\mathcal{B}}$, where the sources are centered at
\[
\left\{
\vec{r'}_{1},\vec{r'}_{2}
\right\}
=
\left\{
(x'_{1},y'_{1}),
(x'_{2},y'_{2})
\right\},
\]
the corresponding density operator is
\begin{equation}
\hat{\rho}_{\mathcal{B}}
=
\frac12
\left(
\ketbra{\psi_{1'}}{\psi_{1'}}
+
\ketbra{\psi_{2'}}{\psi_{2'}}
\right),
\label{eq:hypotheses2}
\end{equation}
where $\ket{\psi_{i'}}$, with $i'=1',2'$, is given by Eq.~\eqref{eq:single-photon}.
We will now address the task of discrimination between the state $\hat{\rho}_{\mathcal{A}}$ in Eq.~\eqref{eq:Hypotheses1} and $\hat{\rho}_{\mathcal{B}}$ in Eq.~\eqref{eq:hypotheses2} associated with two incoherent unordered pair of sources.

\section{Quantum Chernoff bound, Chernoff bound and Fidelity}
\label{section2}
In the binary discrimination between two quantum states $\hat{\rho}_{\mathcal{A}}$ and $\hat{\rho}_{\mathcal{B}}$, similarly to what happens in quantum estimation theory with the quantum Cramér-Rao bound, the minimum achievable probability of error is asymptotically bounded by the quantum Chernoff bound~\cite{helstrom1976quantum,audenaert2007discriminating,nussbaum2009chernoff}. For $M$ independent measurements, the minimum error probability is bounded by the inequality
\begin{equation}
P_{\mathrm{err}}^{(M)}
\leq
\frac{1}{2}
e^{-M\xi_{\mathrm{QCB}}},
\label{eq:quantumchernoffbound}
\end{equation}
where
\begin{equation}
\xi_{\mathrm{QCB}}
=
-\ln
\left[
\min_{0\leq s\leq1}
\Tr
\left(
\hat{\rho}_{\mathcal{A}}^{s}
\hat{\rho}_{\mathcal{B}}^{1-s}
\right)
\right],
\label{eq:quantumchernoffequation}
\end{equation}
is the quantum Chernoff exponent, which determines the exponential asymptotic behavior of the error probability~\cite{audenaert2007discriminating,nussbaum2009chernoff}.
Analogously to estimation theory, where fixing a specific measurement scheme leads to the corresponding classical Fisher information, in a discrimination problem each measurement strategy is associated with a classical Chernoff bound, which quantifies the minimum probability of error achievable with that particular scheme.
Given a specific measurement strategy and the associated probabilities $P(z|H_{\mathcal{A}})$ and $P(z|H_{\mathcal{B}})$, where $z$ denotes the measurement outcome associated with the chosen detection scheme, the corresponding classical Chernoff exponent is\cite{chernoff1952measure}
\begin{equation}
\xi_{\mathrm{C}}
=
-\ln
\left[
\min_{0\leq s\leq1}
\int
\dd z\,
P(z|H_{\mathcal{A}})^{s}
P(z|H_{\mathcal{B}})^{1-s}
\right],
\label{eq:chernoffequation}
\end{equation}
which determines the asymptotic behavior of the minimum discrimination error probability
\begin{equation}
P_{\mathrm{err}}^{(M)}
\leq
\frac{1}{2}e^{-M\xi_{C}},
\label{eq:chernoffbound}
\end{equation}
which as we can see will decay faster for larger values of the Chernoff exponent, corresponding to a better discrimination scheme. The classical and quantum Chernoff exponents are related by the inequality
\begin{equation}
    \xi_{\mathrm{C}}\leq\xi_{\mathrm{QCB}},
    \label{eq:chernoffvsquantum}
\end{equation}
showing that the discrimination performance associated with a specific measurement strategy is always bounded by the ultimate quantum limit, and it is optimal when they are equal~\cite{audenaert2007discriminating,nussbaum2009chernoff}. However, evaluating the quantum Chernoff bound can be difficult in this kind of problems, so it would be convenient to use the upper bound given by~\cite{ calsamiglia2008quantum, lupo2020quantum}, 
\begin{equation}
    \xi_{\mathrm{QCB}}
    \leq
    -2\ln F(\hat{\rho}_{\mathcal{A}},\hat{\rho}_{\mathcal{B}}),
    \label{eq:quantummin}
\end{equation}
where
\begin{equation}
    F(\hat{\rho}_{\mathcal{A}},\hat{\rho}_{\mathcal{B}})
    =
    \Tr
    \sqrt{
    \sqrt{\hat{\rho}_{\mathcal{A}}}
    \hat{\rho}_{\mathcal{B}}
    \sqrt{\hat{\rho}_{\mathcal{A}}}
    }
\end{equation}
is the fidelity between the two states. We show in Appendix~\ref{App:fidelity} that in the two-dimensional case we can obtain a general form for the square of the fidelity
\begin{equation}
    F^{2}(\hat{\rho}_{\mathcal{A}},\hat{\rho}_{\mathcal{B}})=\frac{1}{4}\left(\tau^{2}+\upsilon^{2}+\zeta^{2}+\omega^{2}\right)+\frac{1}{2}\left|\tau\omega-\upsilon\zeta\right|,
    \label{eq:fidimplicit}
\end{equation}
where we have defined the overlaps between the states\begin{equation}
    \begin{aligned}
    \tau=\langle\psi_{1}|\psi_{1'}\rangle, \,\upsilon=\langle\psi_{1}|\psi_{2'}\rangle,\,
    \zeta=\langle\psi_{2}|\psi_{1'}\rangle,\,
    \omega=\langle\psi_{2}|\psi_{2'}\rangle.
    \end{aligned}
    \label{eq:overlaps}
\end{equation}
As shown in Appendix~\ref{App:fidelity}, Eq.~\eqref{eq:fidimplicit} is invariant under the exchange of labels of the sources in either configuration. In particular, it is unchanged under either $\psi_1\leftrightarrow\psi_2$ or $\psi_{1'}\leftrightarrow\psi_{2'}$ in the overlap definitions of Eq.~\eqref{eq:overlaps}, and therefore also under their simultaneous exchange.

\section{Momentum-resolved quantum interference scheme}
\label{section3}
Looking at Fig.~\ref{fig:setup}, we consider the discrimination between two-dimensional configurations $\hat{\rho}_{\mathcal{A}}$ and $\hat{\rho}_{\mathcal{B}}$ of two incoherent thermal sources, in which a probe photon emitted by one of the thermal sources enters one input port of a balanced beam splitter, while at the other input port we inject a reference photon centered at position $\vec{r}_{R}=(x_{R},y_{R})$,
\begin{equation}
\ket{\psi_{R}}
=
\int_{\mathbb{R}^{2}}
\dd^{2}\vec{r}\,
\psi(\vec{r}-\vec{r}_{R})
\hat{b}^{\dagger}_{R}(\vec{r})
\ket{\mathrm{vac}},
\label{eq:refstate}
\end{equation}
where $\hat{b}^{\dagger}_{R}(\vec{r})$ is the bosonic creation operator associated with the reference mode.

The bosonic operators obey the commutation relations
\begin{equation}
[
\hat{a}_{s}(\vec{r}),
\hat{b}^{\dagger}_{s'}(\vec{r'})
]
=
\sqrt{\nu}\,
\delta_{s,s'}
\delta(\vec{r}-\vec{r'}),
\label{eq:commutation}
\end{equation}
with $s,s'=P,R$, and where $0\leq\nu\leq1$ quantifies the degree of indistinguishability between the probe and the reference photons in all degrees of freedom other than position. The case $\nu=1$ corresponds to perfectly indistinguishable photons. This allows us to write
\[
\hat{b}_{s}
=
\sqrt{\nu}\,\hat{a}_{s}
+
\sqrt{1-\nu}\,\hat{d}_{s},
\]
where $\hat{a}$ and $\hat{d}$ are orthogonal modes.

After interfering at the beam splitter, the photons propagate a distance $d$ and are detected in the far field by two single-photon cameras. The cameras resolve the transverse momenta
\[
\vec{k}=\frac{K_{0}}{d}\vec{\mathsf{r}},
\qquad
\vec{k}'=\frac{K_{0}}{d}\vec{\mathsf{r'}},
\]
where $\vec{\mathsf{r}}=(\mathsf{r}_{x},\mathsf{r}_{y})$ and $\vec{\mathsf{r}}'=(\mathsf{r}'_{x},\mathsf{r}'_{y})$ denote the two-dimensional positions of the pixels hit on the cameras. Once the photons arrive at the detectors we obtain the result of a measurement, $(\Delta \vec{K}, X)$, defined by the difference,
\[\Delta \vec{K}=\vec{k}-\vec{k}',\]
in the transverse momenta of the incoming photons,
and $X=A$ for an antibunching event and $X=B$ for a bunching event.

In Appendix~\ref{App:probmomres} we show that the probability associated with the two hypotheses of observing the interfering photon pair in the sampling outcome $(\Delta\vec{K},X)$ are
\begin{equation}
\begin{aligned}
&P_{\nu}(\Delta\vec{K},X|H_{\mathcal{A}})
=
\frac12
C(\Delta\vec{K})
\Big\{
1
+
\alpha(X)\nu
\cos\!\left(
\frac{\Delta\vec{K}\Delta\vec{r}_{12}}{2}
\right)
\\
&\hspace{3.5cm}\times
\cos\!\left[
\Delta\vec{K}(\vec{r}_{R}-\vec{r}_{s})
\right]
\Big\},
\\
&P_{\nu}(\Delta\vec{K},X|H_{\mathcal{B}})
=
\frac12
C(\Delta\vec{K})
\Big\{
1
+
\alpha(X)\nu
\cos\!\left(
\frac{\Delta\vec{K}\Delta\vec{r'}_{12}}{2}
\right)
\\
&\hspace{3.5cm}\times
\cos\!\left[
\Delta\vec{K}(\vec{r}_{R}-\vec{r'}_{s})
\right]
\Big\},
\end{aligned}
\label{eq:probnotcentered}
\end{equation}
where $\alpha(B)=1$, $\alpha(A)=-1$, and
\[
\Delta\vec{r}_{12}
=
\vec{r}_{1}-\vec{r}_{2},
\qquad
\Delta\vec{r'}_{12}
=
\vec{r'}_{1}-\vec{r'}_{2},
\]
while
\[
\vec{r}_{s}
=
\frac{\vec{r}_{1}+\vec{r}_{2}}{2},
\qquad
\vec{r'}_{s}
=
\frac{\vec{r'}_{1}+\vec{r'}_{2}}{2},
\]
are the centroids of the two configurations. The function $C(\Delta\vec{K})$ is an envelope determined by the Fourier transform of the spatial wavepacket. For a Gaussian spatial distribution one obtains
\begin{equation}
C(\Delta\vec{K})
=
\frac{
e^{-\Delta K_x^2/4\sigma_{K_x}^{2}}
}{
\sqrt{4\pi\sigma_{K_x}^{2}}
}
\frac{
e^{-\Delta K_y^2/4\sigma_{K_y}^{2}}
}{
\sqrt{4\pi\sigma_{K_y}^{2}}
},
\label{eq:envelope}
\end{equation}
with variance $\sigma^{2}_{k_x,k_y}=1/4\sigma^{2}_{x,y}$.
Interestingly, these probabilities exhibit quantum beats in $\Delta \vec{K}$, which have a fundamental role in discriminating between the two possible configurations.\\
Furthermore, our scheme has an important experimental advantage, since the measurement is done resolving the momenta, i.e. the conjugate variable of space, the cameras used in the experiment are only required to be able to resolve oscillations with a period
$\propto 1/|\Delta \vec{r}|$, which for small separation $|\Delta \vec{r}|$ is easily achievable with currently available detectors, bypassing the requirement of high precision spatial resolution hindering the performances of direct detection methods. \\
To account for the finite momentum resolution of the detectors, we integrate the probability densities in Eq.~\eqref{eq:probnotcentered} over each detector resolution frame, centred at $\Delta\vec K$ and with widths $\delta K_x$ and $\delta K_y$, such that
\begin{equation}
    \delta K_{x}|\Delta x_{12}|\ll1,\quad \delta K_{y}|\Delta y_{12}|\ll1
    \label{eq:framecondition}
\end{equation}
Provided that the probability densities vary negligibly within each frame, we can approximate them by their values at the frame centre. The resulting probabilities are therefore
\begin{equation}
\begin{aligned}
&p_{\nu}(\Delta\vec{K},X|H_{\mathcal{A}})
=
\frac{\delta K_{x}\delta K_{y}}{2}
C(\Delta\vec{K})
\\
&\times\Big\{
1
+
\alpha(X)\nu
\cos\!\left(
\frac{\Delta\vec{K}\Delta\vec{r}_{12}}{2}
\right)\times
\cos\!\left[
\Delta\vec{K}(\vec{r}_{R}-\vec{r}_{s})
\right]
\Big\},
\\
&p_{\nu}(\Delta\vec{K},X|H_{\mathcal{B}})
=
\frac{\delta K_{x}\delta K_{y}}{2}
C(\Delta\vec{K})
\\
&\times\Big\{
1
+
\alpha(X)\nu
\cos\!\left(
\frac{\Delta\vec{K}\Delta\vec{r'}_{12}}{2}
\right)
\cos\!\left[
\Delta\vec{K}(\vec{r}_{R}-\vec{r'}_{s})
\right]
\Big\},
\end{aligned}
\label{eq:probnotcenteredinteg}
\end{equation}
Thus, within the approximation in Eq.~\eqref{eq:framecondition}, the finite detector resolution introduces only the common multiplicative factor $\delta K_x\delta K_y$ in the probabilities for both hypotheses and both output events. Since this factor is independent of the hypothesis and of the output event, it will not affect the Chernoff coefficients. We can therefore neglect this common factor in the following calculations and work directly with the probability densities in Eq.~\eqref{eq:probnotcentered}.
\section{2D Chernoff bound for momentum-resolved quantum interference scheme}
\label{section4}
We study now the performance of the momentum-resolved quantum interference scheme (MRI) and direct imaging for finite resolution detectors (DD) in different regimes.
Using the probabilities obtained in Eq.~\eqref{eq:probnotcentered}, the Chernoff exponent in Eq~\eqref{eq:chernoffequation} becomes for the momentum-resolved interference scheme
\begin{equation}
\begin{aligned}
&\xi_{MRI}
=
-\ln
\Bigg[
\min_{0\leq s\leq1}
\sum_{X=A,B}
\int
\dd^{2}\Delta\vec{K}\,
\frac12
C(\Delta\vec{K})
\\
&\times
\Bigg\{
1
+
\alpha(X)\nu
\cos\!\left(
\frac{\Delta\vec{K}\Delta\vec{r}_{12}}{2}
\right)
\cos\!\left[
\Delta\vec{K}(\vec{r}_{R}-\vec{r}_{s})
\right]
\Bigg\}^{s}
\\
&\times
\Bigg\{
1
+
\alpha(X)\nu
\cos\!\left(
\frac{\Delta\vec{K}\Delta\vec{r'}_{12}}{2}
\right)
\cos\!\left[
\Delta\vec{K}(\vec{r}_{R}-\vec{r'}_{s})
\right]
\Bigg\}^{1-s}
\Bigg].
\end{aligned}
\label{eq:chernoffgeneral}
\end{equation}

Up to this point, no assumptions have been made regarding the measurement system, and Eq.~\eqref{eq:chernoffgeneral} therefore represents a general result. For simplicity, we now consider the particular case in which the reference photon is aligned with the centroid of the configuration associated with the first hypothesis, 
$\vec{r}_R=\vec{r}_s$. Under this assumption, Eq.~\eqref{eq:chernoffgeneral} simplifies to
\begin{equation}
    \begin{aligned}
    &\xi_{MRI}=-\ln\left[\min_{0\leq s\leq1}\sum_{X=A,B} \int \dd^{2}\Delta\vec{K}\frac{1}{2}C(\Delta \vec{K})\right.\\
    &\times\left\{1+\alpha(X)\nu\cos(\Delta \vec{K}\Delta\vec{r}_{12}/2)\right\}^{s}\\
    &\times\left\{1+\alpha(X)\nu\cos(\Delta \vec{K}\Delta\vec{r'}_{12}/2)\cos\left[\Delta\vec{K}(\vec{r}_{s}-\vec{r'}_{s})\right]\right\}^{1-s},
    \end{aligned}
    \label{eq:chernoffaligned}
\end{equation}
we can see that it depends on the distances between the sources in both cases, $\Delta \vec{r}_{12},\Delta\vec{r'}_{12}$, and on the difference between the centroids $\vec{r}_{s}-\vec{r'}_{s}$.\\
\section{2D Chernoff bound for direct detection}
\label{section5}
For comparison, we also consider direct imaging with a finite-resolution detector. For the two thermal incoherent sources considered in this paper, the spatial probability distributions of each hypothesis are given by
\begin{equation}
\begin{aligned}
P(\vec{r}|H_{\mathcal{A}})
&=
\frac12
\left(
|\psi_{1}(\vec{r})|^{2}
+
|\psi_{2}(\vec{r})|^{2}
\right),\\
P(\vec{r}|H_{\mathcal{B}})
&=
\frac12
\left(
|\psi_{1'}(\vec{r})|^{2}
+
|\psi_{2'}(\vec{r})|^{2}
\right).
\end{aligned}
\label{eq:probdirectdet}
\end{equation}

In a realistic spatially resolved direct detection scenario in which the detector resolution $I$, corresponding to its pixel size, is finite. In many applications such as fluorescence microscopy and single emitter imaging, the width of the wavepacket is typically of the order of a few hundred nanometers~\cite{bornwolf,stallinga2010accuracy}. By contrast, scientific imaging sensors used in optical measurements typically have pixel sizes of the order of a micrometer~\cite{ober2004localization}. Conventional imaging systems require magnification optics to overcome the limitation of pixel size. However, in practice, the additional optical elements may introduce losses and distortions that affect the results of the measurement. Such a requirement is not necessary in the momentum-resolved interference scheme, as it is not needed to directly resolve in the position but only in the conjugate variable, the momentum.

For a discrete detector, we consider the probability that the incoming photons hit a specific pixel, $(k,q)$, in a 2D grid, and to do so we integrate over the area of said pixel, which is related to the resolution $I$ of the detector,
\begin{equation}
P(k,q|H_{j})
=
\int_{x_{k-1}}^{x_{k}}
\dd x
\int_{y_{q-1}}^{y_{q}}
\dd y\,
P(\vec{r}|H_{j}),
\qquad j=\mathcal{A},\mathcal{B}.
\label{eq:probdiscrete}
\end{equation}
The corresponding Chernoff exponent can then be written as
\begin{equation}
\begin{aligned}
    \xi_{DD}=
    &-\ln\min_{0<s<1}\Bigg\{\sum_{k=1}^{n}\sum_{q=1}^{m}\\
    &\left[\frac12\int_{x_{k-1}}^{x_k}\dd x\int_{y_{q-1}}^{y_q}\dd y\left(|\psi_1(\vec{r})|^2+|\psi_2(\vec{r})|^2\right)\right]^s\\
    \times&\left[\frac12\int_{x_{k-1}}^{x_k}\dd x\int_{y_{q-1}}^{y_q}\dd y\left(|\psi_{1'}(\vec{r})|^2+|\psi_{2'}(\vec{r})|^2\right)\right]^{1-s}\Bigg\}.
\end{aligned}
\label{eq:chernoffdiscgeneral}
\end{equation}
This quantity determines the asymptotic exponential scaling of the minimum probability of error achievable with a discrete direct-imaging measurement.\\

\section{Fidelity and Chernoff bound expansion for small displacements}
\label{section6}
We now consider the regime in which the configurations of the sources in the two hypotheses are close, and we write the coordinates of the second hypothesis as
\begin{equation}
(x'_{1},y'_{1}),
(x'_{2},y'_{2})
\rightarrow
(x_{1}+\epsilon,y_{1}+\delta),
(x_{2}+\lambda,y_{2}+\theta),
\label{eq:shifts}
\end{equation}
where $\epsilon,\delta,\lambda,\theta$ are small displacements with respect to the width of the spatial wavepacket, 
$\epsilon,\delta,\lambda,\theta\ll\sigma_{x,y}$.
It is useful to redefine the parameters as
\begin{equation}
a
=
\epsilon-\lambda
=
\Delta x'_{12}-\Delta x_{12},\,
b
=
\delta-\theta
=
\Delta y'_{12}-\Delta y_{12},
\label{eq:parameterchangesep}
\end{equation}
which are the differences of the separations between the two sources in the two hypotheses, and
\begin{equation}
c=\frac{\epsilon+\lambda}{2}=x'_{s}-x_{s},\, d=\frac{\delta+\theta}{2}=y'_{s}-y_{s},
\label{eq:parameterchangecent}
\end{equation}
which are instead the differences between the centroids of the two configurations.\\
In Appendix~\ref{App:fidelity}, we demonstrate that expanding the expression in Eq~\eqref{eq:fidimplicit} in the small displacements, for Gaussian wavepackets, and using Eq.~\eqref{eq:quantummin} we obtain
\begin{equation}
    \begin{aligned}
        \xi_{QCB}\leq&\frac{1}{16}\left[\frac{a^{2}}{\sigma^{2}_{x}}+\frac{b^{2}}{\sigma^{2}_{y}}\right]
        +\frac{1}{16}\left[\frac{(2c)^{2}}{\sigma^{2}_{x}}+\frac{(2d)^{2}}{\sigma^{2}_{y}}\right]\\
        &-\frac{\alpha^{2}}{64}\left[\Delta x\frac{2c}{\sigma^{2}_{x}}+\Delta y\frac{2d}{\sigma^{2}_{y}}\right]^{2},
    \end{aligned}
    \label{eq:fidboun2D}
\end{equation}
where $\alpha=\langle\psi_{1}|\psi_{2}\rangle$ is the overlap between the states of the two sources in the first configuration. We notice that this result is the sum of two contributions, the first related to the variation of the separation between the sources, while the second is related to the variation of the centroid.  So, it is possible to distinguish two different limits for this discrimination problem, one for $c=d=0,$, and one for $a=b=0$. The first happens when the two sources in hypotheses $H_{\mathcal{A}}$ and $H_{\mathcal{B}}$ have the same centroid, for which we obtain
\begin{equation}
    \xi_{QCB}\leq\frac{1}{16}\left[\frac{a^{2}}{\sigma^{2}_{x}}+\frac{b^{2}}{\sigma^{2}_{y}}\right].
    \label{eq:fid2dsamecent}
\end{equation}
In Appendix~\ref{App:chernoffmomres}, we derive the second-order expansion of the Chernoff exponent in Eq.~\eqref{eq:chernoffaligned}, associated with the momentum-resolved quantum interference scheme, in the small displacement regime. This yields
\begin{equation}
\begin{aligned}
\xi_{MRI}
\simeq
&
\frac{1}{8}
\int
\dd^{2}\Delta\vec{K}\,
C(\Delta\vec{K})
\nu^{2}
\left(
\frac{\Delta K_{x}a+\Delta K_{y}b}{2}
\right)^{2}
\\
&\times
\frac{
\sin^{2}
\left(
\frac{\Delta\vec{K}\Delta\vec{r}}{2}
\right)
}{
1-\nu^{2}
\cos^{2}
\left(
\frac{\Delta\vec{K}\Delta\vec{r}}{2}
\right)
},
\end{aligned}
\label{eq:chernoffsecord}
\end{equation}
therefore, the Chernoff exponent depends only on the variation of the relative separation between the sources in the two hypotheses, namely $\Delta x'_{12}-\Delta x_{12}$ and $\Delta y'_{12}-\Delta y_{12}$, rather than on the absolute displacement of the overall configuration.

In the case of indistinguishable photons, $\nu=1$, and for factorizable wavepackets, the expression further simplifies to
\begin{equation}
\xi_{MRI,\nu=1}\simeq\frac{1}{16}\left[\sigma^{2}_{K_{x}}a^{2}+\sigma^{2}_{K_{y}}b^{2}\right]=\frac{1}{64}\left[\frac{a^{2}}{\sigma^{2}_{x}}+\frac{b^{2}}{\sigma^{2}_{y}}\right],
\label{eq:chernoffv1}
\end{equation}
which depends exclusively on the relative displacement parameters $a$ and $b$, and is independent of both the initial source separation and the specific shape of the incoming wavepacket, under the assumption of factorizable spatial wavepackets. In particular, the discrimination performance stays the same as the sources in the first configuration are arbitrarily close. To compare this result with the fidelity based upper bound on the quantum Chernoff exponent, we further
consider the case in which the two configurations have the
same centroid, namely $c=d=0$.
Remarkably, the Chernoff exponent in Eq~\eqref{eq:chernoffv1} saturates the upper bound on the quantum Chernoff exponent in Eq~\eqref{eq:fid2dsamecent} apart from a constant factor
\begin{equation}
    \xi_{MRI}\geq \frac{1}{4}\xi_{QCB}.
    \label{eq:saturation}
    \end{equation}
We emphasize that the performance achieved by the scheme relies on two-photon interference based on transverse momentum resolved measurement. Indeed, we show in Appendix~\ref{App:nonres}, that for measurement that do not resolve the momenta (NRI) the Chernoff bound is
\begin{equation}
\begin{aligned}
    \xi_{\mathrm{NRI}}
    \simeq
    \frac{\nu^2V_A^2}
    {512(1-\nu^2V_A^2)}
    \left(
    \frac{\Delta x_{12}a}{\sigma_x^2}
    +\frac{\Delta y_{12}b}{\sigma_y^2}
    \right)^2,
\end{aligned}
\label{eq:chernoffnonres}
\end{equation}
where
\begin{equation}
    V_A=\frac{1}{2}\sum_{i=1}^{2}
    \exp\left[
    -\frac{(x_R-x_i)^2}{4\sigma_x^2}
    -\frac{(y_R-y_i)^2}{4\sigma_y^2}
    \right].
\end{equation}
As discussed in Appendix~\ref{App:nonres}, Eq.~\eqref{eq:chernoffnonres} is insensitive to relative displacements orthogonal to the initial source separation, differently from the case of momentum-resolved measurements.

We show in Appendix~\ref{App:chernoffdirect} that performing the same perturbative expansion for direct imaging, Eq~\eqref{eq:chernoffdiscgeneral} yields
\begin{equation}
\small
\begin{aligned}
\xi_{\mathrm{DD}}
=
\frac{1}{16}
\sum_{k,q}
\frac{
\left[
\displaystyle
\int_{x_{k-1}}^{x_k}
\dd x
\int_{y_{q-1}}^{y_q}
\dd y
\left(
\partial_x F_x
+
\partial_y F_y
\right)
\right]^2
}{
\displaystyle
\int_{x_{k-1}}^{x_k}
\dd x
\int_{y_{q-1}}^{y_q}
\dd y
\left(
|\psi_1(\vec{r})|^2
+
|\psi_2(\vec{r})|^2
\right)
},
\end{aligned}
\label{eq:chernoffdirsecord}
\end{equation}
where
\begin{equation}
F_x
=
|\psi_1(\vec{r})|^2\epsilon
+
|\psi_2(\vec{r})|^2\lambda,
\end{equation}
and
\begin{equation}
F_y
=
|\psi_1(\vec{r})|^2\delta
+
|\psi_2(\vec{r})|^2\theta.
\end{equation}
Differently from the momentum-resolved scheme, the direct-imaging Chernoff exponent depends explicitly on the detector resolution and on the spatial overlap between the sources.\\

Up to this point, we have considered the ideal scenario in which all the events are detected.
However, direct detection requires the detection of the single photon coming from the two incoherent sources, whereas the momentum-resolved quantum interference scheme requires the successful generation of an independent reference photon and the subsequent detection of both photons.
Let $M_0$ denote the number of probe photons reaching the measurement apparatus, $\eta_r$ the efficiency in generating a reference photon,
and $\eta_{\mathrm{d}}$ the probability of successfully
detecting both photons. The expected number of detected photon pairs is then
\begin{equation}
    M_{MRI} =
    M_0\eta_r\eta_{\mathrm{d}}.
\end{equation}
For direct imaging, denoting by $\eta_{\mathrm{DD}}$ the
overall probability of detecting a source photon, the
corresponding number of detected photons is
\begin{equation}
    M_{\mathrm{DD}} = M_0\eta_{\mathrm{DD}}.
\end{equation}
These efficiencies are independent of the measurement outcome and of the hypothesis considered, so they only affect the number of successful measurements, but not the corresponding Chernoff exponent per detected event.
Defining $R_P$ as the rate of probe photons reaching the
measurement apparatus, then from Eq.~\eqref{eq:chernoffbound}, the number of
successful measurements required to reach an error
probability $P_{\mathrm{err}}^\star$ is
\[M_{i}=\ln[1/(2P_{\mathrm{err}}^\star)]/\xi_{i},\]
where $\xi_{i}$ is
the corresponding Chernoff exponent. Therefore,we can estimate the acquisition times for the two schemese 
\begin{equation}
    T_{MRI}
    \simeq
    \frac{\ln[1/(2P_{\mathrm{err}}^\star)]}
    {R_P\eta_r\eta_{\mathrm{d}}\xi_{MRI}},
    \qquad
    T_{\mathrm{DD}}
    \simeq
    \frac{\ln[1/(2P_{\mathrm{err}}^\star)]}
    {R_P\eta_{\mathrm{DI}}\xi_{\mathrm{DD}}}.
\end{equation}
Thus, if we compare the acquisition times associated to the two methods we do not only take into account their Chernoff
exponents per successful measurement, but the
efficiencies associated with the corresponding experimental apparatuses.

\section{Discrimination in the one dimensional case}
\label{section7}
We finally consider for simplicity the one-dimensional case, where the two sources lie along the $x$ direction.  
In this case, the expression in Eq~\eqref{eq:fidboun2D} simplifies to
\begin{equation}
    \xi_{\mathrm{QCB}}
    \leq
    \frac{a^{2}}{16\sigma_{x}^{2}}
    +
    \left[
    \frac{1}{16\sigma_{x}^{2}}
    -
    \frac{\alpha^{2}\Delta x^{2}}{64\sigma_{x}^{4}}
    \right]
    (2c)^{2},
    \label{eq:quantumupperbound}
\end{equation}
Again, this result is the sum of two contributions, the first,$\propto a^{2}$, related to the variation of the separation between the sources, while the second,$\propto c^{2}$, is related to the variation of the centroid, and in the limit of same centroid for the two configurations we get
\begin{equation}
    \xi_{QCB}\leq\frac{a^{2}}{16\sigma^{2}_{x}}.
    \label{eq:fidc0}
\end{equation}
\begin{figure}
\includegraphics[width=1\columnwidth]{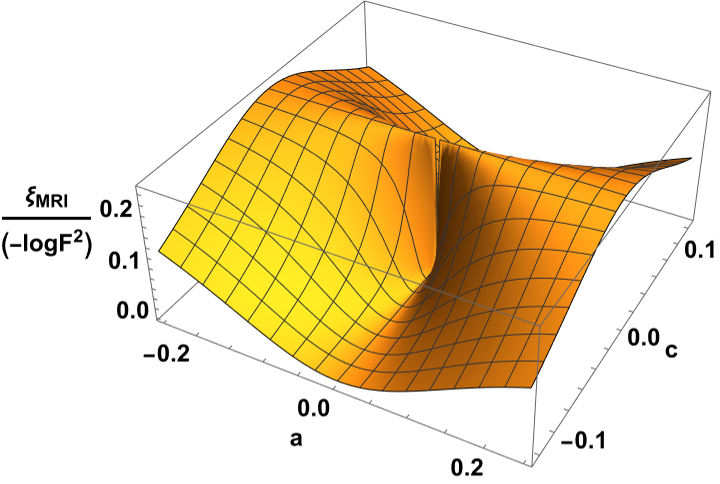}
\caption{Plot of the logarithm of the ratio of the Chernoff exponent for momentum-resolved quantum interference scheme in Eq~\eqref{eq:chernoff1dv1}, normalized to the upper bound of the quantum Chernoff exponent in Eq~\eqref{eq:quantumupperbound} as a function of $a$ and $c$ as defined in Eqs~\eqref{eq:parameterchangesep} and \eqref{eq:parameterchangecent}. We observe that the ratio assumes a maximum constant value of $\frac{1}{4}$ on the $c=0$ line.}
\label{fig:ratiomomresfid}
\end{figure}
The Chernoff exponent in Eq.~\eqref{eq:chernoffsecord} for the momentum-resolved quantum interference scheme in 1D reduces to
\begin{equation}
\begin{aligned}
\xi_{MRI}
\simeq
\frac18
\int
&\dd\Delta K_x\,
C(\Delta K_x)
\nu^2
\left(
\frac{\Delta K_x a}{2}
\right)^2\\
&\times\frac{
\sin^2
\left(
\frac{\Delta K_x\Delta x}{2}
\right)
}{
1-\nu^2
\cos^2
\left(
\frac{\Delta K_x\Delta x}{2}
\right)
}=a^{2}k_{\nu},
\end{aligned}
\label{eq:chernoffsecord1d}
\end{equation}
as shown in Appendix~\ref{App:1D}, and for indistinguishable photons, $\nu=1$, it simplifies to
\begin{equation}
\xi_{MRI,\nu=1}
=
\frac{\sigma_k^2}{16}a^2=\frac{a^{2}}{64\sigma^{2}_{x}},
\label{eq:chernoff1dv1}
\end{equation}
which only depends on the difference of the separation of the two sources in the two hypotheses.\\
Again, comparing this result with the one obtained in Eq~\eqref{eq:fidc0}, in the limit of same centroid, we obtain
\begin{equation}
    \xi_{MRI}\geq \frac{1}{4}\xi_{QCB},
    \end{equation}
as in Eq.~\eqref{eq:saturation}.
In Fig~\ref{fig:ratiomomresfid} we plot the logarithm of the ratio of the Chernoff exponent in Eq~\eqref{eq:chernoff1dv1} normalized to the upper bound in Eq~\eqref{eq:quantumupperbound}, showing that, as expected, the closest we are to the $c=0$ axis the better the method performs compared to the quantum limit.

\begin{figure}
    \centering
    \includegraphics[width=1\linewidth]{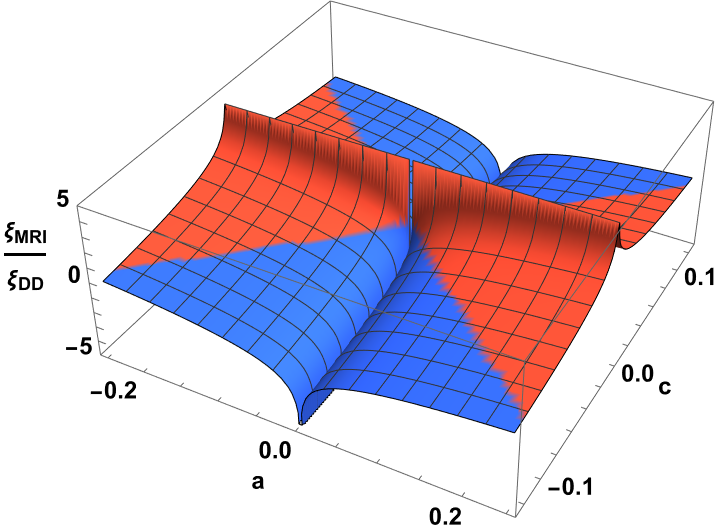}
    \caption{Plot of the logarithm of the ratio of the Chernoff exponent for momentum-resolved method, in Eq~\eqref{eq:chernoff1dv1}, and Chernoff exponent for direct detection, in Eq~\eqref{eq:chernoffdisc1d}, considering a detector with resolution $I=10\sigma_{x}$ as a function of $a$ and $c$ as defined in Eqs~\eqref{eq:parameterchangesep} and \eqref{eq:parameterchangecent}, for a Gaussian wavepacket with variance $\sigma^{2}_{x}=1$, and a displacement $\Delta x=0.5\sigma_{x}$. The red part of the curve highlights the range of values for which the Chernoff exponent in Eq~\eqref{eq:chernoff1dv1} is higher than the one in Eq~\eqref{eq:chernoffdisc1d}, corresponding to a better discrimination performance, while the opposite in blue. We notice that the momentum-resolved quantum interference scheme outperforms direct imaging even for nonzero centroid displacements. In particular the boundary between the two regimes is obtained numerically and corresponds to $a=\pm 2.1874|c|$ for the considered parameters}
    \label{fig:ratiocolored}
\end{figure}

For direct imaging, choosing the centroid position $x_s=0$ and writing
\[
x_{1,2}
=
\pm\frac{\Delta x}{2},
\]
such that 
\[
\psi_{i}(x)=\psi(x\pm\frac{\Delta x}{2}),
\]
we obtain, as shown in Appendix~\ref{App:1D}
    \begin{figure}
\includegraphics[width=1\columnwidth]{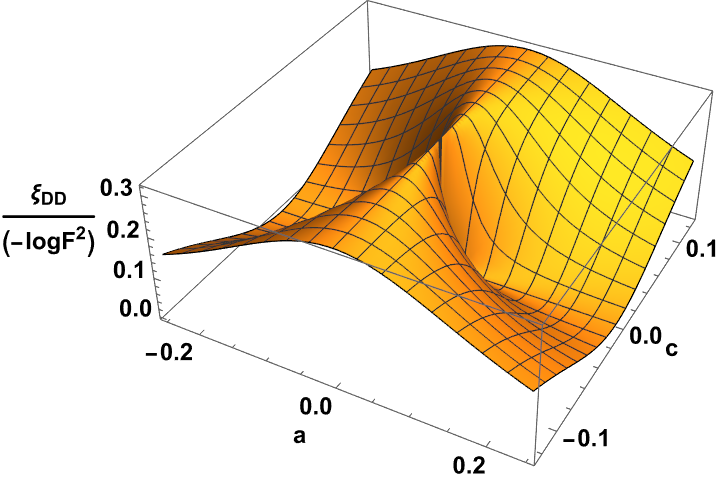}
\caption{Plot of the logarithm of the ratio of the Chernoff exponent for direct imaging in Eq~\eqref{eq:chernoffdisc1d} considering a detector with resolution $I=10\sigma_{x}$ normalized to the upper bound in Eq~\eqref{eq:quantumupperbound} as a function of $a$ and $c$ as defined in Eqs~\eqref{eq:parameterchangesep} and \eqref{eq:parameterchangecent}, for a Gaussian wavepacket with variance $\sigma^{2}_{x}=1$, and a displacement $\Delta x=0.5\sigma_{x}$. We observe that in this case the behavior is opposite to the one in Fig~\ref{fig:ratiomomresfid}, the ratio is maximum on the $a=0$ line, while it gets lower as we approach the $c=0$ line, where it vanishes.}
\label{fig:ratiodirectfid}
\end{figure}
\begin{equation}
\begin{aligned}
\small
&\xi_{DD}=\frac{1}{16}\sum_{k}\\
&\frac{\left(\int_{x_{k-1}}^{x_{k}}\dd x\left[\frac{\dd}{\dd x}\left(|\psi_{1}(x)|^{2}(c+\frac{a}{2})+|\psi_{2}(x)|^{2}(c-\frac{a}{2})\right)\right]\right)^{2}}{\int_{x_{k-1}}^{x_{k}}\dd x\,\left[|\psi_{1}(x)|^{2}+|\psi_{2}(x)|^{2}\right]}
\label{eq:chernoffdisc1d}
\end{aligned}
\end{equation}
which is dependent on the resolution of the detector and explicitly dependent on the shape of the spatial wavepacket in consideration, differently from the momentum-resolved interference technique. In Fig~\ref{fig:ratiodirectfid} we plot the logarithm of the ratio of the Chernoff exponent in Eq~\eqref{eq:chernoffdisc1d}, considering a Gaussian wavepacket with unitary variance $\sigma^{2}_{x}$ and spatial resolution $I=10\sigma_{x}$ and normalized to the upper bound in Eq~\eqref{eq:quantumupperbound}, showing an opposite behavior compared to the momentum-resolved quantum interference scheme, in which the maximum is achieved for values on the $a=0$ axis.
For a comparison between the two methods we plot in Fig~\ref{fig:ratiocolored} the logarithm of the ratio of the Chernoff exponent for momentum-resolved quantum interference method, in Eq~\eqref{eq:chernoff1dv1}, and Chernoff exponent for direct detection, in Eq~\eqref{eq:chernoffdisc1d}, considering again a detector with resolution $I=10\sigma_{x}$. We notice two different regimes for the studied methods. The first, highlighted in red, represents the displacement values in which the momentum-resolved quantum interference scheme performs better than direct imaging, which we can see are distributed around the $c=0$ axis, corresponding to the two sources in the second configuration having small displacements in opposite directions, but not necessarily with the same module. The opposite happens instead for direct imaging, which performs better when in the second configuration the displacements are in the same direction.\\
The crossover between these two regimes can be found numerically, using the expression of the Chernoff bound for direct imaging in Appendix~\ref{App:adv},
for the Gaussian wavepacket and detector parameters considered in Fig.~\ref{fig:ratiodirectfid}, in the case of indistinguishable photons, $\nu=1$, the momentum-resolved quantum interference scheme outperforms direct imaging for
\begin{equation}
|a|>2.1874|c|
\label{eq:adv1}
\end{equation}
The same analysis can also be done for partially distinguishable photons, $\nu<1$. Considering two different values of $\nu$ we find numerically that
\begin{equation}
\begin{aligned}
&\nu=0.95\implies
|a|>3.48643 |c|,\\
&\nu=0.90\implies
|a|>4.40331 |c|,
\end{aligned}
\label{eq:advdiff}
\end{equation}
meaning that for lower values of $\nu$ the regime of advantage of the two-photon interference scheme is reduced, but it is still kept for values around $|c|\sim0$.
This quantitatively confirms that the advantage of the momentum-resolved quantum interference scheme is not restricted to configurations with zero centroid displacement but persists over a finite range of nonzero values of $c$ dependent on the distinguishability $\nu$.
\section{Conclusion}
In this work, we investigated the binary discrimination between two nearby two-dimensional configurations of weak incoherent thermal sources in the sub-Rayleigh regime. We first derived the fidelity between the quantum states associated with the two hypotheses, providing an upper bound on the quantum Chernoff exponent, and showing that it depends on the centroid shift, the variation in the source separation, and the overlap between the corresponding quantum states.

We then analyzed two different measurement strategies: finite-resolution direct imaging and an interferometric scheme exploiting the interference between a probe photon emitted by one of the incoherent sources and a reference photon based on sampling measurements in the photonic transverse momenta. We derived the corresponding classical Chernoff exponents and showed that for the momentum-resolved quantum interference scheme, for indistinguishable photons at the detectors, in the sub-Rayleigh regime, the discrimination performance depends only on the relative sorce displacement between the two configurations, with the resulting exponent remaining finite even when the sources become arbitrarily close, approaching the quantum bound up to a constant factor.

Remarkably, this performance is achieved using only momentum-resolved measurements, without requiring spatial mode demultiplexing of the incoming field and therefore avoiding the drawbacks associated with mode demultiplexing and optical crosstalk. Finally, by comparing the two approaches, we showed that the two measurements exhibit a complementary behavior. In particular, the momentum-resolved quantum interference scheme performs better when the two configurations have approximately equal centroids, where the sources in the second configuration are shifted equally in opposite directions. Instead, direct imaging is more sensitive when the sources keep the same distance and their centroid shifts.
In particular, considering the case of distinguishable photons at the detectors, we have also shown that the existence of these two regimes of complementarity is retained, and the two-photon interference scheme still retains the advantage when the centroids are approximately equal.
This highlights how the two techniques behave differently and can be better suited in different situations. More generally, a combination of the two technique may be suitable and paving the way to novel technologies for spatial discrimination techniques.
These results suggest that momentum-resolved quantum interference, in conjunction with finite-resolution direct imaging, can provide a practical tool for quantum limited performance in sub-Rayleigh source discrimination, as well as the tracking of small relative displacements between incoherent sources and the detection of possible misalignments in optical systems.

\section*{ACKNOWLEDGMENTS}
We thank Paolo Facchi for the helpful discussions. This project was partially supported by the Air Force Office
of Scientific Research under award number FA8655-23-1-
7046.

\onecolumngrid

\appendix

\section{Probabilities in Eq~\eqref{eq:probnotcentered}}
\label{App:probmomres}
Here we show how to derive the probabilities necessary to calculate the Chernoff bound for the problem examined. Using the density operators $\hat{\rho}_{\mathcal{A}},\hat{\rho}_{\mathcal{B}}$, defined in Eq.~\eqref{eq:Hypotheses1} and Eq.~\eqref{eq:hypotheses2} in the main text, corresponding to the two hypotheses $H_{\mathcal{A}}, H_{\mathcal{B}}$
\begin{equation}
\hat{\rho}_{\mathcal{A}}=\frac{1}{2}\left(\ket{\psi_{1}}\bra{\psi_{1}}+\ket{\psi_{2}}\bra{\psi_{2}}\right), \quad \hat{\rho}_{\mathcal{B}}=\frac{1}{2}\left(\ket{\psi_{1'}}\bra{\psi_{1'}}+\ket{\psi_{2'}}\bra{\psi_{2'}}\right),
\end{equation}
in which
\begin{equation}
\ket{\psi_{i}}=\int \dd^2\vec{r}\,\psi(\vec{r}-\vec{r}_{i})\hat{a}^{\dagger}_{P}(\vec{r})\ket{0}, \quad i=1,2
\end{equation}
as a single photon state, with the associated creation operator in the position space, $\hat{a}^{\dagger}_{P}(\vec{r})$, and the spatial wavepacket of the source, $\psi(\vec{r}-\vec{r}_{i})$, centered at position $\vec{r}_{i}=(x_{i},y_{i})$ in the image plane. We consider one photon coming from one of the two sources to impinge on one of the input ports of a balanced beam-splitter, while at the other port we inject a reference photon such that
\begin{equation}
\hat{\rho}_{R}=\ket{\psi_{R}}\bra{\psi_{R}}, \quad \ket{\psi_{R}}=\int \dd^2\vec{r}\,\psi(\vec{r}-\vec{r}_{R})\hat{b}^{\dagger}_{R}(\vec{r})\ket{0},
\end{equation}
where $\vec{r}_{R}$ is the position of the reference source, and $b^{\dagger}_{R}$ is the associated creation operator.\\
To derive the probability $P_{\nu}(\Delta \vec{K}, X| H_{j})$ of detecting the photons either at the same camera ($X=B$, bunching event) or different cameras ($X=A$, antibunching event), when the difference in their transverse momenta is $\Delta \vec{K}= \vec{k}-\vec{k}'=(k_{x}-k'_{x}, k_{y}-k'_{y})$, we evaluate the second-order correlation function related to the two hypotheses
\begin{equation}
G^{(2)}_{j;C,C'}(\alpha_{0}, \vec{\mathsf{r}};\alpha_{1}, \vec{\mathsf{r'}})=\text{Tr}[\hat{\rho}_{j}\hat{E}^{-(\alpha_{0})}_{C}(\vec{\mathsf{r}})E^{-(\alpha_{1})}_{C'}(\vec{\mathsf{r'}})\hat{E}^{+(\alpha_{0})}_{C}(\vec{\mathsf{r}})E^{+(\alpha_{1})}_{C'}(\vec{\mathsf{r'}})]
\end{equation}
which describes when the two photons, either in the first or second hypothesis setting, expressed by the total density operator $\hat{\rho}=\hat{\rho}_{R}\otimes\hat{\rho}_j$, arrive at the cameras $C,C'$ in the position $\vec{\mathsf{r}},\vec{\mathsf{r'}}$, with $\alpha_{i}=a,d$ where $i=R,P$, and $\hat{a},\hat{d}$ are two orthogonal modes, allowing us to rewrite $\hat{b}=\sqrt{\nu}\hat{a}+\sqrt{1-\nu}\hat{d}$. We also define
\begin{equation}
\hat{E}^{+(\alpha)}_{C}(\vec{\mathsf{r}})=\frac{1}{2\pi}\sum_{s=R,P}\int \dd^{2}\vec{r}\,g(\vec{r}, s; \vec{\mathsf{r}}, C)\hat{a}_{s}(\vec{r}),
\end{equation}
representing the positive frequency part of the electric field operator at position $\vec{\mathsf{r}}$ of the camera $C$, with negative part given by $\hat{E}^{-}(\vec{\mathsf{r}})=(\hat{E}^{+}_{C}(\vec{\mathsf{r}}))^{\dagger}$. We also used the Fraunhofer transfer function
\begin{equation}
g(\vec{r}, s;\vec{\mathsf{r}},C)=\frac{e^{i\Phi(s,C)}}{\sqrt{2}}e^{iK_{0}d}e^{-i(K_{0}/d)\vec{r}\cdot\vec{\mathsf{r}}},
\end{equation}
which describes how the photon created by the operator $\hat{\alpha}^{\dagger}_{s},\, s=R,P$, propagates from the initial position $\vec{r}$, hits the beam splitter and arrives at camera $C$ at position $\vec{\mathsf{r}}$ in the far field, acquiring a phase $\Phi(s,C)$ when passing through the beam splitter. We do the calculations now using the state in Hypothesis $H_{\mathcal{A}}$, and write
\begin{equation}
G^{(2)}_{C,C'}(\alpha_{0},\vec{\mathsf{r}};\alpha_{1}, \vec{\mathsf{r'}})=\frac{1}{2}\sum_{i=1,2}\left\{\text{Tr}\left[\ketbra{\psi_{R}}\otimes\ketbra{\psi_{i}}\hat{E}^{-(\alpha_{0})}_{C}(\vec{\mathsf{r}})\hat{E}^{-(\alpha_{1})}_{C'}(\vec{\mathsf{r'}})\hat{E}^{+(\alpha_{0})}_{C}(\vec{\mathsf{r}})\hat{E}^{+(\alpha_{1})}_{C'}(\vec{\mathsf{r'}})\right]\right\}.
\end{equation}
For simplicity we define
\begin{equation}
\hat{E}^{+}_{sC}(\vec{\mathsf{r}})=\frac{1}{2\pi}\int \dd^{2}\vec{r}\,g(\vec{r},s;\vec{\mathsf{r}},C)\hat{\alpha}_{s}(\vec{r})\implies \hat{E}^{+(\alpha)}_{C}(\vec{\mathsf{r}})=\sum_{s}\hat{E}^{+(\alpha)}_{sC}(\vec{\mathsf{r}}),
\end{equation}
which allows us to rewrite
\begin{equation}
G^{(2)}_{C,C'}(\alpha_{0},\vec{\mathsf{r}};\alpha_{1},\vec{\mathsf{r'}})=\frac{1}{2}\sum_{i=1,2}\left\{\sum_{s_{1},s_{2},s_{3},s_{4}}\text{Tr}\left[\ketbra{\psi_{R}}\otimes\ketbra{\psi_{i}}\hat{E}^{-(\alpha_{0})}_{s_{1},C}(\vec{\mathsf{r}})\hat{E}^{-(\alpha_{1})}_{s_{2}C'}(\vec{\mathsf{r'}})\hat{E}^{+(\alpha_{0})}_{s_{3},C}(\vec{\mathsf{r}})\hat{E}^{+(\alpha_{1})}_{s_{4}C'}(\vec{\mathsf{r'}})\right]\right\}.
\end{equation}
We immediately notice that for $s_{1}=s_{2}$ or $s_{3}=s_{4}$ the quantity is zero. So we can rewrite
\begin{equation}
G^{(2)}_{C,C'}(\alpha_{0},\vec{\mathsf{r}};\alpha_{1},\vec{\mathsf{r'}})=\frac{1}{2}\sum_{i=1,2}\left|\sum_{s_{1}=R,P}\bra{\text{vac}}\hat{E}^{+(\alpha_{0})}_{s_{1},C}(\vec{\mathsf{r}})\hat{E}^{+(\alpha_{1})}_{\sigma(s_{1}),C'}(\vec{\mathsf{r'}})\ket{\psi_{R}}\ket{\psi_{i}}\right|^{2}, \quad \sigma(R)=P,\sigma(P)=R,
\end{equation}
so that we can now work in terms of the generic scalar product
\begin{equation}
\begin{aligned}
\bra{\text{vac}}\hat{E}^{+(\alpha)}_{s_{1},C}(\vec{\mathsf{r}})\hat{E}^{+(\beta)}_{\sigma(s_{1}),C'}(\vec{\mathsf{r'}})\ket{\psi_{R}}\ket{\psi_{i}}=&\frac{1}{(2\pi)^{2}}\int \dd^{2}\vec{r}\, \dd^{2}\vec{z}\, \dd^{2}\vec{r'}\, \dd^{2}\vec{z'}\, g(\vec{r}, s_{1};\vec{\mathsf{r}}, C)g(\vec{z},\sigma(s_{1});\vec{\mathsf{r'}},C')\\
&\times\psi_{R}(\vec{r'})\psi_{i}(\vec{z'})\bra{\text{vac}}\hat{\alpha}_{s_{1}}(\vec{r})\hat{\beta}_{\sigma(s_1)}(\vec
{z})\hat{b}^{\dagger}_{R}(\vec{r'})\hat{a}^{\dagger}_{p}(\vec{z'})\ket{\text{vac}}.
\end{aligned}
\end{equation}
The next step consist in the evaluation of the scalar product for the different combinations of $\hat{\alpha}$ and $\hat{\beta}$. We immediately notice that in the case $\hat{\alpha}=\hat{\beta}=\hat{d}$ the scalar product is zero, so we can proceed by analysing the remaining cases.\\
For $\hat{\alpha}=\hat{d}$ and $\hat{\beta}=\hat{a}$, the only contribution comes from the term with $s_{1}=R$, obtaining
\begin{equation}
\begin{aligned}
\bra{\text{vac}}\hat{E}^{+(\hat{d})}_{s_{1},C}(\vec{\mathsf{r}})\hat{E}^{+(\hat{a})}_{\sigma(s_{1}),C'}(\vec{\mathsf{r'}})\ket{\psi_{R}}\ket{\psi_{i}}=&\frac{\sqrt{1-\nu}}{(2\pi)^{2}}\int \dd^{2}\vec{r}\, \dd^{2}\vec{z}\, \dd^{2}\vec{r'}\, \dd^{2}\vec{z'}\, g(\vec{r}, s_{1};\vec{\mathsf{r}}, C)g(\vec{z},\sigma(s_{1});\vec{\mathsf{r'}},C')\\
&\times\psi_{R}(\vec{r'})\psi_{i}(\vec{z'})\delta_{Rs_{1}}\delta(\vec{r}-\vec{r'})\delta(\vec{z}-\vec{z'})\\
=&\delta_{Rs1}\frac{\sqrt{1-\nu}}{(2\pi)^{2}}\int \dd^{2}\vec{r}\, \dd^{2}\vec{z}\, g(\vec{r}, r;\vec{\mathsf{r}}, C)g(\vec{z},p;\vec{\mathsf{r'}},C')\psi_{R}(\vec{r})\psi_{i}(\vec{z}).
\end{aligned}
\end{equation}
In the same fashion, for  $\hat{\alpha}=\hat{a}$ and $\hat{\beta}=\hat{d}$ the only contribution is for $s_{1}=P$, giving
\begin{equation}
\begin{aligned}
\bra{\text{vac}}\hat{E}^{+(\hat{a})}_{s_{1},C}(\vec{\mathsf{r}})\hat{E}^{+(\hat{d})}_{\sigma(s_{1}),C'}(\vec{\mathsf{r'}})\ket{\psi_{R}}\ket{\psi_{i}}=&\frac{\sqrt{1-\nu}}{(2\pi)^{2}}\int \dd^{2}\vec{r}\, \dd^{2}\vec{z}\, \dd^{2}\vec{r'}\, \dd^{2}\vec{z'}\, g(\vec{r}, s_{1};\vec{\mathsf{r}}, C)g(\vec{z},\sigma(s_{1});\vec{\mathsf{r'}},C')\\
&\times\psi_{R}(\vec{r'})\psi_{i}(\vec{z'})\delta_{ps_{1}}\delta(\vec{r}-\vec{z'})\delta(\vec{z}-\vec{r'})\\
=&\delta_{1s1}\frac{\sqrt{1-\nu}}{(2\pi)^{2}}\int \dd^{2}\vec{r}\, \dd^{2}\vec{z}\, g(\vec{r}, p;\vec{\mathsf{r}}, C)g(\vec{z},r;\vec{\mathsf{r'}},C')\psi_{R}(\vec{z})\psi_{i}(\vec{r}).
\end{aligned}
\end{equation}
And last one, for $\hat{\alpha}=\hat{a}$ and $\hat{\beta}=\hat{a}$ we obtain
\begin{equation}
\begin{aligned}
\bra{\text{vac}}\hat{E}^{+(\hat{a})}_{s_{1},C}(\vec{\mathsf{r}})\hat{E}^{+(\hat{a})}_{\sigma(s_{1}),C'}(\vec{\mathsf{r'}})\ket{\psi_{R}}\ket{\psi_{i}}=&\frac{\sqrt{\nu}}{(2\pi)^{2}}\int \dd^{2}\vec{r}\, \dd^{2}\vec{z}\, \dd^{2}\vec{r'}\, \dd^{2}\vec{z'}\, g(\vec{r}, s_{1};\vec{\mathsf{r}}, C)g(\vec{z},\sigma(s_{1});\vec{\mathsf{r'}},C')\\
&\times\psi_{R}(\vec{r'})\psi_{i}(\vec{z'})\left(\delta_{Rs_{1}}\delta(\vec{r}-\vec{r'})\delta(\vec{z}-\vec{z'})+\delta_{Ps_{1}}\delta(\vec{r}-\vec{z'})\delta(\vec{z}-\vec{r'})\right)\\
=&\frac{\sqrt{\nu}}{(2\pi)^{2}}\left(+\delta_{Rs1}\int \dd^{2}\vec{r}\, \dd^{2}\vec{z}\, g(\vec{r}, r;\vec{\mathsf{r}}, C)g(\vec{z},p;\vec{\mathsf{r'}},C')\psi_{R}(\vec{r})\psi_{i}(\vec{z})\right.\\
&\left.+\delta_{Ps1}\int \dd^{2}\vec{r}\, \dd^{2}\vec{z}\, g(\vec{r}, p;\vec{\mathsf{r}}, C)g(\vec{z},r;\vec{\mathsf{r'}},C')\psi_{R}(\vec{z})\psi_{i}(\vec{r})\right).
\end{aligned}
\end{equation}
We can now manipulate these integrals to make it evident that they consist of the Fourier transform of the spatial wavepackets $\psi(\vec{r})$. We consider one of these terms given that they all share a similar form
\begin{equation}
\frac{1}{2\pi}\int \dd^{2}\vec{r}\,g(\vec{r},R;\vec{\mathsf{r}},C)\psi_{R}(\vec{r})=\frac{1}{2\pi}\frac{e^{i\Phi(0,C)}}{\sqrt{2}}e^{iK_{0}d}\int \dd^{2}\vec{r}\,e^{-i(K_{0}/d)\vec{r}_{R}\cdot\vec{\mathsf{r}}}\psi\left(\vec{r}-\vec{r}_{R}\right)=\frac{e^{i\Phi(0,C)}}{\sqrt{2}}e^{iK_{0}d}e^{-i(K_{0}/d)\vec{r}_{R}\vec{\mathsf{r}}}\phi\left(\vec{\mathsf{r}}\frac{K_{0}}{d}\right),
\end{equation}
where we defined the Fourier transform, $\phi(\cdot)$, of the spatial wavepacket in the momentum space. So we can substitute to obtain the correlation functions:
\begin{equation}
\begin{aligned}
&G^{(2)}_{C,C'}(\hat{d}, \vec{\mathsf{r}};\hat{d};\vec{\mathsf{r'}})=0,\\
&G^{(2)}_{C,C'}(\hat{a}, \vec{\mathsf{r}};\hat{d}; \vec{\mathsf{r'}})=\frac{1-\nu}{4}\left|\phi(\vec{k})\right|^{2}\left|\phi(\vec{k'})\right|^{2},\\
&G^{(2)}_{C,C'}(\hat{d},\vec{\mathsf{r}};\hat{a},\vec{\mathsf{r'}})=\frac{1-\nu}{4}\left|\phi(\vec{k})\right|^{2}\left|\phi(\vec{k'})\right|^{2},\\
&G^{(2)}_{C,C'}(\hat{a},\vec{\mathsf{r}};\hat{a},\vec{\mathsf{r'}})=\frac{\nu}{4}\left|\phi(\vec{k})\right|^{2}\left|\phi(\vec{k'})\right|^{2}\left\{2+Re\left[e^{i\left(\Phi(0,C)+\Phi(1,C')-\Phi(1,C)-\Phi(0,C')\right)}\left(e^{-i\left(\vec{k}-\vec{k'}\right)\Delta \vec{r}_{1}}+e^{-i\left(\vec{k}-\vec{k'}\right)\Delta \vec{r}_{2}}\right)\right]\right\},
\end{aligned}
\end{equation}
where we defined $\Delta \vec{r}_{1}=\vec{r}_{R}-\vec{r}_{1}$ and $\Delta \vec{r}_{2}=\vec{r}_{R}-\vec{r}_{2}$, while $\vec{k}=\vec{\mathsf{r}}\left(K_{0}/d\right)$ and $\vec{k'}=\vec{\mathsf{r'}}\left(K_{0}/d\right)$ are the transverse momenta of the incoming photons. We can now find the probabilities of the photons bunching or antibunching. The beam splitter acts like a unitary operator, in particular it holds that $\Phi(0,C)+\Phi(1,C')-\Phi(1,C)-\Phi(0,C')=\pi$ for a bunching event and $\Phi(0,C)+\Phi(1,C')-\Phi(1,C)-\Phi(0,C')=-\pi$ for an antibunching one. The probability of an antibunching event is
\begin{equation}
P_{\nu}(\vec{k},\vec{k'},A)=\sum_{\alpha,\beta=a,d}G^{(2)}_{12}(\alpha,\vec{\mathsf{r}};\beta,\vec{\mathsf{r'}})=\frac{1}{2}\left|\phi(\vec{k})\right|^{2}\left|\phi(\vec{k'})\right|^{2}\left[1-\frac{\nu}{2}\left(\cos\left[\left(\vec{k}-\vec{k'}\right)\Delta \vec{r}_{1}\right]+\cos\left[\left(\vec{k}-\vec{k'}\right)\Delta \vec{r}_{2}\right]\right)\right]
\end{equation}
and for a bunching event
\begin{equation}
P_{\nu}(\vec{k},\vec{k'},B)=\sum_{\alpha,\beta=a,d}\frac{G^{(2)}_{11}(\alpha,\vec{\mathsf{r}};\beta,\vec{\mathsf{r'}})+G^{(2)}_{22}(\alpha,\vec{\mathsf{r}};\beta,\vec{\mathsf{r'}})}{2}=\frac{1}{2}\left|\phi(\vec{k})\right|^{2}\left|\phi(\vec{k'})\right|^{2}\left[1+\frac{\nu}{2}\left(\cos\left[\left(\vec{k}-\vec{k'}\right)\Delta \vec{r}_{1}\right]+\cos\left[\left(\vec{k}-\vec{k'}\right)\Delta \vec{r}_{2}\right]\right)\right].
\end{equation}
Doing a change of variables $\vec{K}=(\vec{k}+\vec{k'})/2$ and $\Delta \vec{K}=\vec{k}-\vec{k'}$, we can perform an integration over $\vec{K}$ to get
\begin{equation}
P_{\nu}(\Delta \vec{K}, X)=\frac{1}{2}C(\Delta \vec{K})\left[1+\alpha(X)\frac{\nu}{2}\left(\cos(\Delta \vec{K}\Delta \vec{r}_{1})+\cos(\Delta \vec{K}\Delta \vec{r}_{2})\right)\right],
\label{eq:supplprob}
\end{equation}
where we introduced $\alpha(X)$, which is equal to $+1$ for a bunching event and to $-1$ for an antibunching event, and $C(\Delta \vec{K})=\int \dd^{2}\,\vec{K}\left|\phi(\vec{K}+\Delta \vec{K}/2)\right|^{2}\left|\phi(\vec{K}-\Delta \vec{K}/2)\right|^{2}$. Afterwards, we define a new set of parameters $\Delta \vec{r}_{12}= \vec{r}_{1}-\vec{r}_{2}$ and $\vec{r}_{s}=(\vec{r}_{1}+\vec{r}_{2})/2$, which allows us to rewrite Eq~\eqref{eq:supplprob} as Eq~\eqref{eq:probnotcentered} in the main text
\begin{equation}
P_{\nu}(\Delta \vec{K}, X|H_{\mathcal{A}})=\frac{1}{2}C(\Delta \vec{K})\left\{1+\alpha(X)\nu\cos(\Delta \vec{K}\Delta \vec{r}_{12}/2)\cos\left[\Delta \vec{K}(\vec{r}_{R}-\vec{r}_{s})\right]\right\}.
\label{eq:supplprob1}
\end{equation}
Using the same approach for the second hypothesis, we get
\begin{equation}
P_{\nu}(\Delta \vec{K}, X|H_{\mathcal{B}})=\frac{1}{2}C(\Delta \vec{K})\left\{1+\alpha(X)\nu\cos(\Delta \vec{K}\Delta \vec{r}_{(12)'}/2)\cos\left[\Delta \vec{K}(\vec{r}_{R}-\vec{r}_{s'})\right]\right\},
\label{eq:supplprob2}
\end{equation}
In which $\Delta \vec{r}_{(12)'}=\vec{r}_{1'}-\vec{r}_{2'}$ and $\vec{r}_{s'}=(\vec{r}_{1'}+\vec{r}_{2'})/2$.

\section{Chernoff bounds in Eqs~\eqref{eq:chernoffsecord} and \eqref{eq:chernoffv1}}
\label{App:chernoffmomres}
In this section, we evaluate the Chernoff bounds in Eqs~\eqref{eq:chernoffsecord} and \eqref{eq:chernoffv1} in the main text. Given two hypotheses and their relative probabilities as a function of a variable $z$, $P(z|H_{\mathcal{A}}),P(z|H_{\mathcal{B}})$, the Chernoff bound can be calculated as~\cite{chernoff1952measure}
\begin{equation}
\xi_{MRI}=-\text{ln}\min_{0< s< 1}\left\{\int \dd x\,P(z|H_{\mathcal{A}})^{s}P(z|H_{\mathcal{B}})^{1-s}\right\},
\end{equation}
which means that Chernoff bound is obtained for the value of the parameter $s$ that minimizes the quantity inside the brackets. In our discrimination problem, using the probabilities in Eq~\eqref{eq:probnotcentered} this quantity becomes
\begin{equation}
\begin{aligned}
\xi_{MRI}=-\text{ln}\min_{0<s< 1}\sum_{X=A,B}\int \dd^{2} \Delta \vec{K}\,\frac{1}{2}C(\Delta \vec{K})&\left\{1+\alpha(X)\nu\cos(\Delta \vec{K}\Delta \vec{r}_{12}/2)\cos\left[\Delta \vec{K}(\vec{r}_{R}-\vec{r}_{s})\right]\right\}^{s}\\
&\times\left\{1+\alpha(X)\nu\cos(\Delta\vec{K}\Delta\vec{r}_{(12)'}/2)\cos\left[\Delta\vec{K}(\vec{r}_{R}-\vec{r}_{s'})\right]\right\}^{1-s}.
\end{aligned}
\end{equation}
As an analytical treatment of this quantity would be
impossible as it is, we now consider the regime in which the two configurations differ only
by small displacements compared with the width of the
spatial wavepacket, $\sigma_{x,y}$. We can therefore express the positions in hypothesis $H_\mathcal{B}$ in terms of those in
hypothesis $H_\mathcal{A}$ as
\begin{equation}
(x_{1'},y_{1'}),(x_{2'},y_{2'})\implies(x_{1}+\epsilon,y_{1}+\delta),(x_{2}+\lambda,y_{2}+\theta),
\label{eq:supplshifts}
\end{equation} 
as in Eq.~\eqref{eq:shifts} in the main text, where we defined the small displacements, $\epsilon,\delta,\lambda,\theta\ll\sigma_{x,y}$.
This allows us to rewrite 
\begin{equation}
(\Delta \vec{r}_{12},\vec{r}_{s}),(\Delta \vec{r}_{(12)'},\vec{r}_{s'})\implies(\Delta\vec{r},\vec{r}_{s}),(\Delta \vec{r}+\vec{u},\vec{r}_{s}+\vec{v}),
\end{equation}
in which $\vec{u}=(\epsilon-\lambda,\delta-\theta)=(a,b)$ and $\vec{v}=(\frac{\epsilon+\lambda}{2},\frac{\delta+\theta}{2})=(c,d)$. So the Chernoff bound becomes
\begin{equation}
\begin{aligned}
\xi_{MRI}=-\text{ln}\min_{0< s< 1}\sum_{X=A,B}\int \dd^{2} \Delta \vec{K}\,\frac{1}{2}C(\Delta \vec{K})&\left\{1+\alpha(X)\nu\cos(\Delta \vec{K}\Delta \vec{r}/2)\cos\left[\Delta \vec{K}(\vec{r}_{R}-\vec{r}_{s})\right]\right\}^{s}\\
&\times\left\{1+\alpha(X)\nu\cos\left[\Delta\vec{K}(\Delta\vec{r}+\vec{u})/2\right]\cos\left[\Delta\vec{K}(\vec{r}_{R}-\vec{r}_{s}-\vec{v})\right]\right\}^{1-s}.
\end{aligned}
\label{eq:supplChernunsimplified}
\end{equation}
We can rewrite the second line for $\vec{u}\simeq 0,\vec{v}\simeq 0$, expanding it in terms of $a,b,c,d$ up to the second order
\begin{equation}
\begin{aligned}
f(a,b,c,d)=\left\{1+\alpha(X)\nu\cos\left[\Delta K_{x}(\Delta x+a)/2+\Delta K_{y}\left(\Delta y+b\right)/2\right]\cos\left[\Delta K_{x}(x_{R}-x_{s}-c)+\Delta K_{y}(y_{R}-y_{s}-d)\right]\right\}^{1-s}
\end{aligned}
\end{equation}
The zeroth order term is
\begin{equation}
f(\vec{0})=\left\{1+\alpha(X)\nu\cos\left[\Delta K_{x}\Delta x/2+\Delta K_{y}\Delta y/2\right]\cos\left[\Delta K_{x}(x_{R}-x_{s})+\Delta K_{y}(y_{R}-y_{s})\right]\right\}^{1-s}=g(X, \Delta \vec{K})^{1-s},
\label{eq:supplf0}
\end{equation}
We immediately see that this is equal to the term in the first line of Eq~\eqref{eq:supplChernunsimplified}, and for simplicity we call it $g(X,\Delta \vec{K})$.\\
The first order term is
\begin{equation}
\begin{aligned}
\sum_{z=a,b,c,d}\left.\frac{\partial f}{\partial z}\right|_{\vec{0}}\dd z=&(1-s)\left\{1+\alpha(X)\nu\cos\left[\Delta K_{x}\Delta x/2+\Delta K_{y}\Delta y/2\right]\cos\left[\Delta K_{x}(x_{R}-x_{s})+\Delta K_{y}(y_{R}-y_{s})\right]\right\}^{-s}\\
&\times\alpha(X)\nu\left\{\left[\frac{\Delta K_{x}a+\Delta K_{y}b}{2}\right]\left[-\sin\left(\frac{\Delta K_{x}\Delta x+\Delta K_{y}\Delta y}{2}\right)\right]\cos\left[\Delta K_{x}(x_{R}-x_{s})+\Delta K_{y}(y_{R}-y_{s})\right]\right.\\
&\left.-\left[\Delta K_{x}c+\Delta K_{y}d\right]\cos\left[(\frac{\Delta K_{x}\Delta x+\Delta K_{y}\Delta y}{2}\right]\left[-\sin\left[\Delta K_{x}(x_{R}-x_{s})+\Delta K_{y}(y_{R}-y_{s})\right]\right]\right\}\\
&=\alpha(X)\nu g(X,\Delta \vec{K})^{-s}(1-s) \left[\frac{\Delta K_{x}a+\Delta K_{y}b}{2}r(\Delta \vec{K})+\left(\Delta K_{x}c+\Delta K_{y}d\right)t(\Delta \vec{K})\right],
\end{aligned}
\end{equation}
in which, for simplicity, we defined the functions $r(\Delta \vec{K})$ and $t(\Delta \vec{K})$.\\
Finally, the second order term is
\begin{equation}
\begin{aligned}
\frac{1}{2}\sum_{z,w=a,b,c,d}\left.\frac{\partial^{2} f}{\partial z\partial w}\right|_{\vec{0}}\dd z\dd w=&\frac{1}{2}(-s)(1-s)g(X,\Delta \vec{K})^{-s-1}\nu^{2}\times\left[\frac{\Delta K_{x}a+\Delta K_{y}b}{2}r(\Delta \vec{K})+\left(\Delta K_{x}c+\Delta K_{y}d\right)t(\Delta \vec{K})\right]^{2}\\
&+\frac{1}{2}\alpha(X)\nu g(X,\Delta \vec{K})^{-s}\times [m(\Delta \vec{K}, a,b,c,d)],
\end{aligned}
\end{equation}
where the explicit form of $m(\Delta \vec{r},a,b,c,d)$ is not important as it will be shown next.
So now we can put these back in Eq~\eqref{eq:supplChernunsimplified}, and we obtain
\begin{equation}
\begin{aligned}
\xi_{MRI}=&-\text{ln}\min_{0< s< 1}\sum_{X=A,B}\int \dd^{2} \Delta \vec{K}\frac{1}{2}C(\Delta \vec{K})g(X,\Delta \vec{K})^{s}\times\left\{g(X,\Delta \vec{K})^{1-s}\right.\\
&\left.+\alpha(X)\nu g(X,\Delta \vec{K})^{-s} \left[\frac{\Delta K_{x}a+\Delta K_{y}b}{2}r(\Delta \vec{K})+\left(\Delta K_{x}c+\Delta K_{y}d\right)t(\Delta \vec{K})\right]\right.\\
&\left.+\frac{1}{2}(-s)(1-s)g(X,\Delta \vec{K})^{-s-1}\nu^{2}\times\left[\frac{\Delta K_{x}a+\Delta K_{y}b}{2}r(\Delta \vec{K})+\left(\Delta K_{x}c+\Delta K_{y}d\right)t(\Delta \vec{K})\right]^{2}\right.\\
&\left.+\frac{1}{2}\alpha(X)\nu g(X,\Delta \vec{K})^{-s}\times [m(\Delta \vec{K}, a,b,c,d)]\right\}\\
=&-\text{ln}\min_{0< s< 1}\sum_{X=A,B}\int \dd^{2} \Delta \vec{K}\frac{1}{2}C(\Delta \vec{K})\left\{g(X,\Delta \vec{K})\right.\\
&\left.+\alpha(X)\nu \left[\frac{\Delta K_{x}a+\Delta K_{y}b}{2}r(\Delta \vec{K})+\left(\Delta K_{x}c+\Delta K_{y}d\right)t(\Delta \vec{K})\right]+\right.\\
&\left.+\frac{1}{2}(-s)(1-s)g(X,\Delta \vec{K})^{-1}\nu^{2}\times\left[\frac{\Delta K_{x}a+\Delta K_{y}b}{2}r(\Delta \vec{K})+\left(\Delta K_{x}c+\Delta K_{y}d\right)t(\Delta \vec{K})\right]^{2}\right.\\
&\left.+\frac{1}{2}\alpha(X)\nu g(X,\Delta \vec{K})^{-s}\times [m(\Delta \vec{K}, a,b,c,d)]\right\}
\end{aligned}
\label{eq:supplchernoffexpand}
\end{equation}
Now, summing over $X=A,B$, remembering that $\alpha(A)=-1$ and $\alpha(B)=1$, we immediately notice that the second line and the fourth line in Eq~\eqref{eq:supplchernoffexpand} cancel out as they are linear in $\alpha(X)$.
So we can rewrite
\begin{equation}
\begin{aligned}
\xi_{MRI}=&-\text{ln}\min_{0< s<1}\sum_{X=A,B}\int \dd^{2} \Delta \vec{K}\frac{1}{2}C(\Delta \vec{K})\left\{g(X,\Delta \vec{K})\right.\\
&\left.+\frac{1}{2}(-s)(1-s)g(X,\Delta \vec{K})^{-1}\nu^{2}\times\left[\frac{\Delta K_{x}a+\Delta K_{y}b}{2}r(\Delta \vec{K})+\left(\Delta K_{x}c+\Delta K_{y}d\right)t(\Delta \vec{K})\right]^{2}\right\}.
\end{aligned}
\end{equation}
Now, using the explicit form of $g(X,\Delta \vec{K})$ in Eq~\eqref{eq:supplf0} we get
\begin{equation}
\begin{aligned}
\xi_{MRI}=&-\text{ln}\min_{0< s< 1}\int \dd^{2} \Delta \vec{K}C(\Delta \vec{K})\left\{1
+\frac{1}{2}s(s-1)\nu^{2}\frac{\left[\frac{\Delta K_{x}a+\Delta K_{y}b}{2}r(\Delta \vec{K})+\left(\Delta K_{x}c+\Delta K_{y}d\right)t(\Delta \vec{K})\right]^{2}}{1-\nu^{2}\cos^{2}\left[\frac{\Delta \vec{K}\Delta \vec{r}}{2}\right]\cos^{2}\left[(\Delta \vec{K}(\vec{r}_{R}-\vec{r}_{s}))\right]}\right\}.
\end{aligned}
\end{equation}
As the logarithm is a monotonic function, we can minimize it by minimizing its argument over $s$, which corresponds to minimizing $s(s-1)$, satisfied for $s=1/2$. So we get
\begin{equation}
\begin{aligned}
\xi_{MRI}=&-\text{ln}\int \dd^{2} \Delta \vec{K}C(\Delta \vec{K})\left\{1
-\frac{1}{8}\nu^{2}\frac{\left[\frac{\Delta K_{x}a+\Delta K_{y}b}{2}r(\Delta \vec{K})+\left(\Delta K_{x}c+\Delta K_{y}d\right)t(\Delta \vec{K})\right]^{2}}{1-\nu^{2}\cos^{2}\left[\frac{\Delta \vec{K}\Delta \vec{r}}{2}\right]\cos^{2}\left[(\Delta \vec{K}(\vec{r}_{R}-\vec{r}_{s}))\right]}\right\},
\end{aligned}
\end{equation}
which represents the expression of the Chernoff bound for a generic shift of the two sources.\\
We can now consider the special case in which our reference photon is aligned with the centroid of the configuration in hypothesis $H_{\mathcal{A}}$, so $\vec{r}_{R}=\vec{r}_{s}$. In this case $t(\Delta \vec{K})=0$, and many terms in the expression simplify, obtaining
\begin{equation}
\begin{aligned}
\xi_{MRI}=&-\text{ln}\left\{1-\frac{1}{8}\int \dd^{2} \Delta \vec{K}C(\Delta \vec{K})
\nu^{2}\left[\frac{\Delta K_{x}a+\Delta K_{y}b}{2}\right]^{2}\frac{\sin^{2}(\left[\frac{\Delta \vec{K}\Delta\vec{r}}{2}\right])}{1-\nu^{2}\cos^{2}\left[\frac{\Delta \vec{K}\Delta \vec{r}}{2}\right]}\right\},
\end{aligned}
\end{equation}
Using the fact that $\ln(1+x)\simeq x$ for small values of $x$, we obtain Eq~\eqref{eq:chernoffsecord} in the main text
\begin{equation}
\begin{aligned}
\xi_{MRI}\simeq&\frac{1}{8}\int \dd^{2} \Delta \vec{K}C(\Delta \vec{K})
\nu^{2}\left[\frac{\Delta K_{x}a+\Delta K_{y}b}{2}\right]^{2}\frac{\sin^{2}(\left[\frac{\Delta \vec{K}\Delta\vec{r}}{2}\right])}{1-\nu^{2}\cos^{2}\left[\frac{\Delta \vec{K}\Delta \vec{r}}{2}\right]}.
\end{aligned}
\end{equation}
In the limit of perfectly indistinguishable photons, $\nu=1$, and for factorizable spatial wavepackets,  we get Eq~\eqref{eq:chernoffv1}
\begin{equation}
\xi_{MRI,\nu=1}=\frac{1}{16}\left[\sigma^{2}_{K_{x}}a^{2}+\sigma^{2}_{K_{y}}b^{2}\right],
\end{equation}
in which $\sigma^{2}_{K}$ is the variance of the photonic wavepacket in the momentum space. We can see that this quantity is independent from $\Delta \vec{r}$, but only depends on the difference of the shifts between the sources, $a,b$.

\section{Chernoff bound in Eq~\eqref{eq:chernoffnonres}}
\label{App:nonres}
In this section, we study the Chernoff bound associated with measurements in which  the momentum difference
between the two detected photons is not resolved, and only
the bunching or antibunching outcome is recorded. Integrating
the probability in Eq.~\eqref{eq:probnotcentered} over the transverse momentum
difference, we obtain
\begin{equation}
    P_\nu(X|H_j)
    =\frac{1}{2}\left[1+\alpha(X)\nu V_j\right],
\end{equation}
where, for Gaussian wavepackets,
\begin{equation}
    V_j=\frac{1}{2}\sum_{i=1}^{2}
    \exp\left[
    -\frac{(x_R-x_i^{(j)})^2}{4\sigma_x^2}
    -\frac{(y_R-y_i^{(j)})^2}{4\sigma_y^2}
    \right].
\end{equation}

The corresponding Chernoff exponent can then be written as
\begin{equation}
\begin{aligned}
    \xi_{\mathrm{NRI}}
    =-\ln\min_{0\leq s\leq 1}
    \frac{1}{2}\sum_{X=A,B}\left[1+\alpha(X)\nu V_{H_\mathcal{A}}\right]^s
    {}\times&
    \left[1+\alpha(X)\nu V_{\mathcal{B}}\right]^{1-s}.
\end{aligned}
\label{eq:HOM_marginal_chernoff}
\end{equation}

Expanding this expression up to the second order in the
displacement parameters and considering the reference aligned with the centroid of the first configuration, analogously to what was done in the former section, it is possible to show that the Chernoff exponent assumes the form
\begin{equation}
\begin{aligned}
    \xi_{\mathrm{NRI}}
    \simeq
    \frac{\nu^2V_A^2}
    {512(1-\nu^2V_A^2)}
    \left(
    \frac{\Delta x_{12}a}{\sigma_x^2}
    +\frac{\Delta y_{12}b}{\sigma_y^2}
    \right)^2.
\end{aligned}
\label{eq:nonrescomp}
\end{equation}
We observe that the Chernoff exponent also depends on the separation between the sources in the initial configuration. In particular, the term appearing in parentheses in Eq.~\eqref{eq:nonrescomp} can be rewritten as
\begin{equation}
\begin{aligned}
\frac{\Delta x_{12}a}{\sigma_x^2}
+\frac{\Delta y_{12}b}{\sigma_y^2}
=
\left(\frac{\Delta x_{12}}{\sigma_x},
\frac{\Delta y_{12}}{\sigma_y}\right)
\cdot
\left(\frac{a}{\sigma_x},
\frac{b}{\sigma_y}\right),
\end{aligned}
\end{equation}
which represents the scalar product between the initial source-separation vector and the relative displacement vector, with each component weighted by the corresponding PSF width. Consequently, the second order contribution to the Chernoff exponent vanishes whenever these two vectors are orthogonal. In other words, standard non-resolved bunching and antibunching measurements are insensitive to relative displacements orthogonal to the initial source separation. This contrasts with the case of momentum resolved measurements in Eq.~\eqref{eq:chernoffv1}, where the Chernoff exponent depends separately from $a^{2}$ and $b^{2}$, independently of the source separation, and is nonzero for any nonzero relative displacement.

\section{Chernoff bound in Eq~\eqref{eq:chernoffdirsecord}}
\label{App:chernoffdirect}

In this section we calculate the Chernoff bound in Eq~\eqref{eq:chernoffdirsecord}, relative to the same discrimination problem when employing a finite resolution detector resolving in the spatial domain.
We start from the two probabilities in Eq~\eqref{eq:probdirectdet} related to two hypotheses $H_{\mathcal{A}},H_{\mathcal{B}}$, for a perfect detector
\begin{equation}
P(\vec{r}|H_{\mathcal{A}})=\frac{1}{2}\left(\left|\psi_{1}(\vec{r})\right|^{2}+\left|\psi_{2}(\vec{r})\right|^{2}\right),\quad P(\vec{r}|H_{\mathcal{B}})=\frac{1}{2}\left(\left|\psi_{1'}(\vec{r})\right|^{2}+\left|\psi_{2'}(\vec{r})\right|^{2}\right),
\end{equation}
where, for a Gaussian wavepacket, 
\begin{equation}
\left|\psi_{i}(\vec{r})\right|^{2}=\frac{1}{\sqrt{2\pi\sigma^{2}_{x}}}\exp\left\{-\frac{(x-x_{i})^{2}}{2\sigma^{2}_{x}}\right\}\frac{1}{\sqrt{2\pi\sigma^{2}_{y}}}\exp\left\{-\frac{(y-y_{i})^{2}}{2\sigma^{2}_{y}}\right\}, \quad i=1,2,1',2'
\label{eq:gausswavep}
\end{equation}
Now, using the same assumptions we used in Eqs~\eqref{eq:supplshifts} we rewrite
\begin{equation}
P(\vec{r}|H_{\mathcal{A}})=\frac{1}{2}\left[f(x-x_{1}, y-y_{1})+f(x-x_{2},y-y_{2})\right],\quad P(\vec{r}|H_{\mathcal{B}})=\frac{1}{2}\left[f(x-x_{1}-\epsilon, y-y_{1}-\delta)+f(x-x_{2}-\lambda,y-y_{2}-\theta)\right],
\end{equation}
where $f(x-x_{i},y-y_{i})=|\psi_{i}(\vec{r})|^{2},\, i=1,2$.
Now to find the probabilities for a measurement with a finite resolution detector we divide its area into a grid of pixels and calculate the probability of the detection happening in a specific pixel, represented by a rectangle in that grid. Considering $L$ and $H$ to be the total length and total height of the detector, we divide the integration space, respectively, in $n$ and $m$ intervals equally spaced, such that 
\begin{equation}
\sum^{n}_{k=1}x_{k}-x_{k-1}=L, \quad \sum^{m}_{q=1}y_{q}-y_{q-1}=H.
\end{equation}
This allows us to rewrite the probability of a photon hitting a specific pixel as
\begin{equation}
P(k,q|H_{j})=\int_{x_{k-1}}^{x_{k}}\dd x\,\int_{y_{q-1}}^{y_{q}}\dd y\, P(\vec{r}|H_{j}),
\label{eq:suppldiscimp}
\end{equation}
and consequently the form of the Chernoff bound is 
\begin{equation}
\xi_{DD}=-\ln\min_{0<s<1}\left\{\sum^{n}_{k=1}\sum^{m}_{q=1}P(k,q|H_{\mathcal{A}})^{s}P(k,q|H_{\mathcal{B}})^{1-s}\right\}.
\end{equation}
In this case, too, we proceed by expanding up to the second order $P(k,q|H_{\mathcal{B}})$ for small $\epsilon,\delta,\lambda,\theta$, obtaining
\begin{equation}
\begin{aligned}
P(k,q|H_{\mathcal{B}})^{1-s}& \simeq\left\{\frac{1}{2}\int_{x_{k-1}}^{x_{k}}\dd x\,\int_{y_{q-1}}^{y_{q}}\dd y\left[ f(x-x_{1},y-y_{1})+f(x-x_{2},y-y_{2})\right]\right\}^{1-s}\\
&+(1-s)\left\{\frac{1}{2}\int_{x_{k-1}}^{x_{k}}\dd x\,\int_{y_{q-1}}^{y_{q}}\dd y \left[f(x-x_{1},y-y_{1})+f(x-x_{2},y-y_{2})\right]\right\}^{-s}\\
&\times\left\{\frac{1}{2}\int_{x_{k-1}}^{x_{k}}\dd x\,\int_{y_{q-1}}^{y_{q}}\dd y\left[\left.\frac{\dd}{\dd \epsilon}f(x-x_{1}-\epsilon,y-y_{1}-\delta)\right|_{\epsilon=0,\delta=0}\epsilon+\left.\frac{\dd}{\dd \delta}f(x-x_{1}-\epsilon,y-y_{1}-\delta)\right|_{\epsilon=0,\delta=0}\delta\right.\right.\\
&+\left.\left.\left.\frac{\dd}{\dd \lambda}f(x-x_{2}-\lambda,y-y_{2}-\theta)\right|_{\lambda=0,\theta=0}\lambda+ \left.\frac{\dd}{\dd \theta}f(x-x_{2}-\lambda,y-y_{2}-\theta)\right|_{\lambda=0,\theta=0}\theta\right]\right\}\\
&+\frac{1}{2}(-s)(1-s)\left\{\frac{1}{2}\int_{x_{k-1}}^{x_{k}}\dd x\,\int_{y_{q-1}}^{y_{q}}\dd y \left[f(x-x_{1},y-y_{1})+f(x-x_{2},y-y_{2})\right]\right\}^{-s-1}\\
&\times\left\{\frac{1}{2}\int_{x_{k-1}}^{x_{k}}\dd x\,\int_{y_{q-1}}^{y_{q}}\dd y\left[\left.\frac{\dd}{\dd \epsilon}f(x-x_{1}-\epsilon,y-y_{1}-\delta)\right|_{\epsilon=0,\delta=0}\epsilon+\left.\frac{\dd}{\dd \delta}f(x-x_{1}-\epsilon,y-y_{1}-\delta)\right|_{\epsilon=0,\delta=0}\delta\right.\right.\\
&+\left.\left.\left.\frac{\dd}{\dd \lambda}f(x-x_{2}-\lambda,y-y_{2}-\theta)\right|_{\lambda=0,\theta=0}\lambda+ \left.\frac{\dd}{\dd \theta}f(x-x_{2}-\lambda,y-y_{2}-\theta)\right|_{\lambda=0,\theta=0}\theta\right]\right\}^{2}\\
+&\frac{1}{2}(1-s)\left\{\frac{1}{2}\int_{x_{k-1}}^{x_{k}}\dd x\,\int_{y_{q-1}}^{y_{q}}\dd y \left[f(x-x_{1},y-y_{1})+f(x-x_{2},y-y_{2})\right]\right\}^{-s}\\
&\times\left\{\frac{1}{2}\int_{x_{k-1}}^{x_{k}}\dd x\,\int_{y_{q-1}}^{y_{q}}\dd y\left[\left.\frac{\dd^{2}}{\dd \epsilon^{2}}f(x-x_{1}-\epsilon,y-y_{1}-\delta)\right|_{\epsilon=0,\delta=0}\epsilon^{2}+2\left.\frac{\dd^{2}}{\dd\epsilon\dd \delta}f(x-x_{1}-\epsilon,y-y_{1}-\delta)\right|_{\epsilon=0,\delta=0}\epsilon\delta\right.\right.\\
&\left.\left.+\left.\frac{\dd^{2}}{\dd \delta^{2}}f(x-x_{1}-\epsilon,y-y_{1}-\delta)\right|_{\epsilon=0,\delta=0}\delta^{2}+\left.\frac{\dd^{2}}{\dd \lambda^{2}}f(x-x_{2}-\lambda,y-y_{2}-\theta)\right|_{\lambda=0,\theta=0}\lambda^{2}\right.\right.\\
&\left.\left.+ 2\left.\frac{\dd^{2}}{\dd \lambda\dd\theta}f(x-x_{2}-\lambda,y-y_{2}-\theta)\right|_{\lambda=0,\theta=0}\lambda\theta+\left.\frac{\dd^{2}}{\dd \theta^{2}}f(x-x_{2}-\lambda,y-y_{2}-\theta)\right|_{\lambda=0,\theta=0}\theta^{2}\right]\right\}\\\\
&=P(k,q|H_{\mathcal{A}})^{1-s}+(1-s)P(k,q|H_{\mathcal{A}})^{-s}\\
&\times\left\{\frac{1}{2}\int_{x_{k-1}}^{x_{k}}\dd x\,\int_{y_{q-1}}^{y_{q}}\dd y\left[\left.\frac{\dd}{\dd \epsilon}f(x-x_{1}-\epsilon,y-y_{1}-\delta)\right|_{\epsilon=0,\delta=0}\epsilon+\left.\frac{\dd}{\dd \delta}f(x-x_{1}-\epsilon,y-y_{1}-\delta)\right|_{\epsilon=0,\delta=0}\delta\right.\right.\\
&+\left.\left.\left.\frac{\dd}{\dd \lambda}f(x-x_{2}-\lambda,y-y_{2}-\theta)\right|_{\lambda=0,\theta=0}\lambda+ \left.\frac{\dd}{\dd \theta}f(x-x_{2}-\lambda,y-y_{2}-\theta)\right|_{\lambda=0,\theta=0}\theta\right]\right\}\\
&+\frac{1}{2}(-s)(1-s)P(k,q|H_{\mathcal{A}})^{-s-1}\\
&\times\left\{\frac{1}{2}\int_{x_{k-1}}^{x_{k}}\dd x\,\int_{y_{q-1}}^{y_{q}}\dd y\left[\left.\frac{\dd}{\dd \epsilon}f(x-x_{1}-\epsilon,y-y_{1}-\delta)\right|_{\epsilon=0,\delta=0}\epsilon+\left.\frac{\dd}{\dd \delta}f(x-x_{1}-\epsilon,y-y_{1}-\delta)\right|_{\epsilon=0,\delta=0}\delta\right.\right.\\
&+\left.\left.\left.\frac{\dd}{\dd \lambda}f(x-x_{2}-\lambda,y-y_{2}-\theta)\right|_{\lambda=0,\theta=0}\lambda+ \left.\frac{\dd}{\dd \theta}f(x-x_{2}-\lambda,y-y_{2}-\theta)\right|_{\lambda=0,\theta=0}\theta\right]\right\}^{2}\\
&+\frac{1}{2}(1-s)P(k,q|H_{\mathcal{A}})^{-s}&\times\left\{\frac{1}{2}\int_{x_{k-1}}^{x_{k}}\dd x\,\int_{y_{q-1}}^{y_{q}}\dd y\left[\left.\frac{\dd^{2}}{\dd \epsilon^{2}}f(x-x_{1}-\epsilon,y-y_{1}-\delta)\right|_{\epsilon=0,\delta=0}\epsilon^{2}+2\left.\frac{\dd^{2}}{\dd\epsilon\dd \delta}f(x-x_{1}-\epsilon,y-y_{1}-\delta)\right|_{\epsilon=0,\delta=0}\epsilon\delta\right.\right.\\
&\times\left\{\frac{1}{2}\int_{x_{k-1}}^{x_{k}}\dd x\,\int_{y_{q-1}}^{y_{q}}\dd y\left[\left.\frac{\dd^{2}}{\dd \epsilon^{2}}f(x-x_{1}-\epsilon,y-y_{1}-\delta)\right|_{\epsilon=0,\delta=0}\epsilon^{2}+2\left.\frac{\dd^{2}}{\dd\epsilon\dd \delta}f(x-x_{1}-\epsilon,y-y_{1}-\delta)\right|_{\epsilon=0,\delta=0}\epsilon\delta\right.\right.\\
&\left.\left.+\left.\frac{\dd^{2}}{\dd \delta^{2}}f(x-x_{1}-\epsilon,y-y_{1}-\delta)\right|_{\epsilon=0,\delta=0}\delta^{2}+\left.\frac{\dd^{2}}{\dd \lambda^{2}}f(x-x_{2}-\lambda,y-y_{2}-\theta)\right|_{\lambda=0,\theta=0}\lambda^{2}\right.\right.\\
&\left.\left.+ 2\left.\frac{\dd^{2}}{\dd \lambda\dd\theta}f(x-x_{2}-\lambda,y-y_{2}-\theta)\right|_{\lambda=0,\theta=0}\lambda\theta+\left.\frac{\dd^{2}}{\dd \theta^{2}}f(x-x_{2}-\lambda,y-y_{2}-\theta)\right|_{\lambda=0,\theta=0}\theta^{2}\right]\right\},
\end{aligned}
\label{eq:supplexpanH2}
\end{equation}
also here we expressed the results in terms of the probability of hypothesis $H_{\mathcal{A}}$ in Eq~\eqref{eq:suppldiscimp}. We now insert this quantity into the expression of the Chernoff bound in Eq~\eqref{eq:supplexpanH2}
\begin{equation}
\begin{aligned}
\xi_{DD}&=-\ln\min_{0<s<1}\left\{\sum^{n}_{k=1}\sum^{m}_{q=1}P(k,q|H_{\mathcal{A}})^{s}P(k,q|H_{\mathcal{B}})^{1-s}\right\}\\
&=-\ln\min_{0<s<1}\sum^{n}_{k=1}\sum^{m}_{q=1}\left\{P(k,q|H_{\mathcal{A}})\right.\\
&\left.+(1-s)\frac{1}{2}\int_{x_{k-1}}^{x_{k}}\dd x\,\int_{y_{q-1}}^{y_{q}}\dd y\left[\left.\frac{\dd}{\dd \epsilon}f(x-x_{1}-\epsilon,y-y_{1}-\delta)\right|_{\epsilon=0,\delta=0}\epsilon+\left.\frac{\dd}{\dd \delta}f(x-x_{1}-\epsilon,y-y_{1}-\delta)\right|_{\epsilon=0,\delta=0}\delta\right.\right.\\
&+\left.\left.\left.\frac{\dd}{\dd \lambda}f(x-x_{2}-\lambda,y-y_{2}-\theta)\right|_{\lambda=0,\theta=0}\lambda+ \left.\frac{\dd}{\dd \theta}f(x-x_{2}-\lambda,y-y_{2}-\theta)\right|_{\lambda=0,\theta=0}\theta\right]\right.\\
&\left.+\frac{1}{2}(-s)(1-s)P(k,q|H_{\mathcal{A}})^{-1}\right.\\
&\times\left.\left[\frac{1}{2}\int_{x_{k-1}}^{x_{k}}\dd x\,\int_{y_{q-1}}^{y_{q}}\dd y\left.\frac{\dd}{\dd \epsilon}f(x-x_{1}-\epsilon,y-y_{1}-\delta)\right|_{\epsilon=0,\delta=0}\epsilon+\left.\frac{\dd}{\dd \delta}f(x-x_{1}-\epsilon,y-y_{1}-\delta)\right|_{\epsilon=0,\delta=0}\delta\right.\right.\\
&+\left.\left.\left.\frac{\dd}{\dd \lambda}f(x-x_{2}-\lambda,y-y_{2}-\theta)\right|_{\lambda=0,\theta=0}\lambda+ \left.\frac{\dd}{\dd \theta}f(x-x_{2}-\lambda,y-y_{2}-\theta)\right|_{\lambda=0,\theta=0}\theta\right]^{2}\right.\\
&+\left.\frac{1}{2}(1-s)\int_{x_{k-1}}^{x_{k}}\dd x\,\int_{y_{q-1}}^{y_{q}}\dd y\frac{1}{2}\left[\left.\frac{\dd^{2}}{\dd \epsilon^{2}}f(x-x_{1}-\epsilon,y-y_{1}-\delta)\right|_{\epsilon=0,\delta=0}\epsilon^{2}+2\left.\frac{\dd^{2}}{\dd\epsilon\dd \delta}f(x-x_{1}-\epsilon,y-y_{1}-\delta)\right|_{\epsilon=0,\delta=0}\epsilon\delta\right.\right.\\
&\left.\left.+\left.\frac{\dd^{2}}{\dd \delta^{2}}f(x-x_{1}-\epsilon,y-y_{1}-\delta)\right|_{\epsilon=0,\delta=0}\delta^{2}+\left.\frac{\dd^{2}}{\dd \lambda^{2}}f(x-x_{2}-\lambda,y-y_{2}-\theta)\right|_{\lambda=0,\theta=0}\lambda^{2}\right.\right.\\
&\left.\left.+ 2\left.\frac{\dd^{2}}{\dd \lambda\dd\theta}f(x-x_{2}-\lambda,y-y_{2}-\theta)\right|_{\lambda=0,\theta=0}\lambda\theta+\left.\frac{\dd^{2}}{\dd \theta^{2}}f(x-x_{2}-\lambda,y-y_{2}-\theta)\right|_{\lambda=0,\theta=0}\theta^{2}\right]\right\},
\end{aligned}
\end{equation}
which we see is logarithm of the sum of four contributes, that we can analyse one by one.\\
The zeroth order is the sum over all the pixels of the probability of finding the photon in one pixel
\begin{equation}
\sum_{k=1}^{n}\sum_{q=1}^{m}P(k,q|H_{\mathcal{A}})=1,
\end{equation}
and as such it is simply the unity.\\
For the first order contribute lets consider the first term. Using the fact that $\frac{\dd}{\dd b}f(a-b)=-\frac{\dd}{\dd a}f(a-b)$, and summing over $k,q$, we can rewrite it as
\begin{equation}
\propto\int\int \dd x\dd y\,\left(-\frac{\dd}{\dd x}f(x-x_{1},y-y_{1})\epsilon\right),
\end{equation}
and knowing that $f$ is an even function, the derivative with respect to $x$ will be an odd function, so the integral over a symmetric domain is zero. The same applies to the other first order terms.\\
For the last second order contribute, lets again consider the first term. Summing over $k,q$, we can write it as
\begin{equation}
\propto\epsilon^{2}\int\int \dd x\dd y\,\left(\frac{\dd^{2}}{\dd \epsilon^{2}}f(x-x_{1}-\epsilon,y-y_{1}-\delta)\right)=\epsilon^{2}\frac{\dd^{2}}{\dd \epsilon^{2}}\int\int \dd x\dd y\,f(x-x_{1}-\epsilon,y-y_{1}-\delta),
\end{equation}
with a simple change of coordinate in the integral $x'=x-\epsilon,y'=y-\delta$, and remembering that $f$ is a normalized two dimensional wavepacket, we obtain
\begin{equation}
\epsilon^{2}\frac{\dd^{2}}{\dd \epsilon^{2}}\int\int \dd x\dd y\,f(x-x_{1},y-y_{1})=\epsilon^{2}\frac{\dd^{2}}{\dd \epsilon^{2}}(1)=0,
\end{equation}
and the same applies to the other terms.\\
The first second order term survives and is the one giving the behavior of the Chernoff bound.
\begin{equation}
\begin{aligned}
\xi_{DD}&=-\ln\min_{0<s<1}\sum^{n}_{k=1}\sum^{m}_{q=1}\left\{1\right.\\
&\left.+\frac{1}{2}(-s)(1-s)P(k,q|H_{\mathcal{A}})^{-1}\right.\\
&\times\left.\left[\frac{1}{2}\int_{x_{k-1}}^{x_{k}}\dd x\,\int_{y_{q-1}}^{y_{q}}\dd y\left.\frac{\dd}{\dd \epsilon}f(x-x_{1}-\epsilon,y-y_{1}-\delta)\right|_{\epsilon=0,\delta=0}\epsilon+\left.\frac{\dd}{\dd \delta}f(x-x_{1}-\epsilon,y-y_{1}-\delta)\right|_{\epsilon=0,\delta=0}\delta\right.\right.\\
&+\left.\left.\left.\frac{\dd}{\dd \lambda}f(x-x_{2}-\lambda,y-y_{2}-\theta)\right|_{\lambda=0,\theta=0}\lambda+ \left.\frac{\dd}{\dd \theta}f(x-x_{2}-\lambda,y-y_{2}-\theta)\right|_{\lambda=0,\theta=0}\theta\right]^{2}\right\}.
\end{aligned}
\end{equation}
It is easy to show in this case too that the minimum is achieved for $s=\frac{1}{2}$. Once we do the substitution, and using again the fact that $\ln(1+x)\simeq x$ and $\frac{\dd}{\dd y}f(x-y)=-\frac{\dd}{\dd x}f(x-y)$, we obtain the Chernoff bound in Eq~\eqref{eq:chernoffdirsecord}
\begin{equation}
\hspace{-1cm}
\xi_{DD}=\frac{1}{16}\sum_{k,q}\left\{\frac{\left(\int_{x_{k-1}}^{x_{k}}\dd x\int_{y_{q-1}}^{y_{q}}\dd y\left[\frac{\dd}{\dd x}\left(|\psi_{1}(\vec{r})|^{2}\epsilon+|\psi_{2}(\vec{r})|^{2}\lambda\right)+\frac{\dd}{\dd y}\left(|\psi_{1}(\vec{r})|^{2}\delta+|\psi_{2}(\vec{r})|^{2}\theta\right)\right]\right)^{2}}{\int_{x_{k-1}}^{x_{k}}\dd x\,\int_{y_{q-1}}^{y_{q}}\dd y\left[|\psi_{1}(\vec{r})|^{2}+|\psi_{2}(\vec{r})|^{2}\right]}\right\},
\end{equation}
where $|\psi_{i}(\vec{r})|$ are the Gaussian wavepackets defined in Eq~\eqref{eq:gausswavep} 
\section{Chernoff bounds in Eqs.~\eqref{eq:chernoffsecord1d},~\eqref{eq:chernoff1dv1} and~\eqref{eq:chernoffdisc1d} in the 1D case}
\label{App:1D}
We now demonstrate the Chernoff bounds for the particular case in which the two sources, in both hypotheses $H_{\mathcal{A}}$ and $H_{\mathcal{B}}$, lie on the same axis, which we choose to be the x-axis. 
In this case the equations simplify given that
$\Delta y=0,\, b=0,$ so the Chernoff bound for the momentum-resolved quantum interference scheme, Eq.(B15), can be rewritten as
\begin{equation}
\begin{aligned}
\xi_{MRI}\simeq&\frac{1}{8}\int \dd \Delta K_{x}C(\Delta K_{x})
\nu^{2}\left[\frac{\Delta K_{x}a}{2}\right]^{2}\frac{\sin^{2}\left[\frac{\Delta K_{x}\Delta x}{2}\right]}{1-\nu^{2}\cos^{2}\left[\frac{\Delta K_{x}\Delta x}{2}\right]}=a^{2}k_{\nu},
\label{eq:1dhom}
\end{aligned}
\end{equation}
and for indistinguishable photons, $\nu=1$
\begin{equation}
    \xi_{MRI}\simeq\frac{\sigma^{2}_{k}}{16}a^2=\frac{a^{2}}{64\sigma^{2}_{x}}.
    \label{eq:1dhomnu1}
\end{equation}
While, given that $\delta=0,\,\theta=0$, Eq(C14) becomes
\begin{equation}
\xi_{DD}=\frac{1}{16}\sum_{k}\left\{\frac{\left(\int_{x_{k-1}}^{x_{k}}\dd x\left[\frac{\dd}{\dd x}\left(|\psi_{1}(x)|^{2}\epsilon+|\psi_{2}(x)|^{2}\lambda\right)\right]\right)^{2}}{\int_{x_{k-1}}^{x_{k}}\dd x\,\left[|\psi_{1}(x)|^{2}+|\psi_{2}(x)|^{2}\right]}\right\},
\end{equation}
without loss of generality we consider $x_{1,2}=x_{s}\pm\Delta x/2$, and set $x_{s}=0$, so
\begin{equation}
\begin{aligned}
\xi_{DD}=&\frac{1}{16}\sum_{k}\left\{\frac{\left(\int_{x_{k-1}}^{x_{k}}\dd x\left[\frac{\dd}{\dd x}\left(|\psi(x-\Delta x/2)|^{2}\epsilon+|\psi(x+\Delta x/2)|^{2}\lambda\right)\right]\right)^{2}}{\int_{x_{k-1}}^{x_{k}}\dd x\,\left[|\psi(x-\Delta x/2)|^{2}+|\psi(x+\Delta x/2)|^{2}\right]}\right\}\\
=&\frac{1}{16}\sum_{k}\left\{\frac{\left(\int_{x_{k-1}}^{x_{k}}\dd x\left[\frac{\dd}{\dd x}\left(|\psi(x-\Delta x/2)|^{2}(c+\frac{a}{2})+|\psi(x+\Delta x/2)|^{2}(c-\frac{a}{2})\right)\right]\right)^{2}}{\int_{x_{k-1}}^{x_{k}}\dd x\,\left[|\psi(x-\Delta x/2)|^{2}+|\psi(x+\Delta x/2)|^{2}\right]}\right\}.
\end{aligned}
\label{eq:1Ddirectfull}
\end{equation}
\section{Crossover in Eqs.~\eqref{eq:adv1} and~\eqref{eq:advdiff}}
\label{App:adv}
In this section, we find an analytical expression for the crossover between the two-photon interference method and the direct detection method.\\
Starting from Eq.~\eqref{eq:1Ddirectfull} we can define
\begin{equation}
    Q_{k}=\int_{x_{k-1}}^{x_{k}}\dd x\,\left[|\psi(x-\Delta x/2)|^{2}+|\psi(x+\Delta x/2)|^{2}\right],
    \label{eq:denominatordirect}
\end{equation}
and 
\begin{equation}
    L_{1k}=\int_{x_{k-1}}^{x_{k}}\dd x\,\frac{\dd}{\dd x}\left|\psi(x-\Delta x/2)\right|^{2}, \quad L_{2k}=\int_{x_{k-1}}^{x_{k}}\dd x\,\frac{\dd}{\dd x}\left|\psi(x+\Delta x/2)\right|^{2},
    \label{eq:numeratordirect}
\end{equation}
so we can rewrite Eq.~\eqref{eq:1Ddirectfull} as 
\begin{equation}
    \xi_{DD}=\frac{1}{16}\sum_{k}\frac{\left[L_{1k}(c+\frac{a}{2})+L_{2k}(c-\frac{a}{2})\right]^{2}}{Q_{k}}.
\end{equation}
After some straightforward algebra, we obtain 
\begin{equation}
    \xi_{DD}=\mathsf{A}a^{2}+\mathsf{B}ac+\mathsf{C}c^{2},
    \label{eq:1Ddirectsimplified}
\end{equation}
where
\begin{equation}
    \mathsf{A}=\frac{1}{64}\sum_{k}\frac{(L_{1k}-L_{2k})^{2}}{Q_{k}}, \quad \mathsf{B}=\frac{1}{16}\sum_{k}\frac{(L^{2}_{1k}-L^{2}_{2k})}{Q_{k}}, \quad\mathsf{C}=\frac{1}{16}\sum_{k}\frac{(L_{1k}+L_{2k})^{2}}{Q_{k}},
\end{equation}
are coefficients depending on the detector resolution and the initial separation.\\
We can compare Eq.~\eqref{eq:1dhom} and Eq.~\eqref{eq:1Ddirectsimplified} to find for which values of $a$ and $c$ we obtain $\xi_{MRI}>\xi_{DD}$, which is verified for
\begin{equation}
    a^{2}k_{\nu}>\mathsf{A}a^{2}+\mathsf{B}ac+\mathsf{C}c^{2},
\end{equation}
which, solved with respect to $a$ gives
\begin{equation}
    a\gtrless\frac{\mathsf{B}c\pm\sqrt{\mathsf{B^{2}}c^{2}+4c^{2}\mathsf{C}\left(k_{\nu}-\mathsf{A}\right)}}{2\left(k_{\nu}-\mathsf{A}\right)}.
    \label{eq:1Dcrossrover}
\end{equation}
Eq.~\eqref{eq:1Dcrossrover} in general ensures the existence of a regime of advantage as long as
\begin{equation}
    \mathsf{B^{2}}+4\mathsf{C}\left(k_{\nu}-\mathsf{A}\right)\geq0\implies k_{\nu}\geq\mathsf{A}-
    \frac{\mathsf{B}^{2}}{4\mathsf{C}},
\end{equation}
which in turn establishes a bound on the possible values of $\nu$ for which two-photon interference can beat direct detection.\\
For the Gaussian wavepacket and detector parameters considered in Fig.~\ref{fig:ratiodirectfid} in the main text, for perfectly indistinguishable photons, $\nu=1$, we obtain
\begin{equation}
|a|>2.1874|c|,
\end{equation}
which is Eq.~\eqref{eq:adv1} in the main text. For partially distinguishable photons, the corresponding conditions become
\begin{equation}
\begin{aligned}
\nu=0.95 &: \quad |a|>3.48643|c|,\\
\nu=0.90 &: \quad |a|>4.40331|c|,
\end{aligned}
\end{equation}
which is Eq.~\eqref{eq:advdiff} in the main text.
\section{Fidelity}
\label{App:fidelity}
In a hypothesis testing problem the Chernoff exponent associated with a fixed measurement is upper bounded by the quantum Chernoff exponent, $\xi_{\mathrm{meas}}\leq\xi_{\mathrm{QCB}}$. Sometimes, calculating the quantum Chernoff can be challenging, but we can use the inequality
\begin{equation}
    \xi_{QCB}\leq-2\ln F(\hat{\rho}_{\mathcal{A}},\hat{\rho}_{\mathcal{B}}),
    \label{eq:quantum-fid}
\end{equation}
where $F(\hat{\rho}_{\mathcal{A}},\hat{\rho}_{\mathcal{B}})=\text{Tr}\left[\sqrt{\sqrt{\hat{\rho}_{\mathcal{A}}}\hat{\rho}_{\mathcal{B}}\sqrt{\hat{\rho}_{\mathcal{A}}}}\right]$ is the fidelity between the two states $\hat{\rho}_{\mathcal{A}},\hat{\rho}_{\mathcal{B}}$ in Eq~\eqref{eq:Hypotheses1} and Eq~\eqref{eq:hypotheses2} in the main text~\cite{jozsa1994fidelity,audenaert2007discriminating}. First, through simple algebra, we diagonalize the states obtaining
\begin{equation}
    \hat{\rho}_{\mathcal{A}}=\gamma_{+}\ketbra{\phi_{+}}{\phi_{+}}+\gamma_{-}\ketbra{\phi_{-}}{\phi_{-}},\quad \gamma_{\pm}=\frac{1\pm\alpha}{2},\,\ket{\phi_{\pm}}=\frac{\ket{\psi_{1}}\pm\ket{\psi_{2}}}{\sqrt{2(1\pm\alpha)}},
    \label{eq:diagon1}
\end{equation}
where we defined the overlap $\alpha=\langle\psi_{1}|\psi_{2}\rangle$. We do the same for the second hypothesis
\begin{equation}
    \hat{\rho}_{\mathcal{B}}=l_{+}\ketbra{\chi_{+}}{\chi_{+}}+l_{-}\ketbra{\chi_{-}}{\chi_{-}},\quad l_{\pm}=\frac{1\pm\beta}{2},\,\ket{\chi_{\pm}}=\frac{\ket{\psi_{1'}}\pm\ket{\psi_{2'}}}{\sqrt{2(1\pm\beta)}},
    \label{eq:diagon2}
\end{equation}
where we defined the overlap $\beta=\langle\psi_{1'}|\psi_{2'}\rangle$.\\
This allows us to rewrite
\begin{equation}
    \sqrt{\hat{\rho}_{\mathcal{A}}}\hat{\rho}_{\mathcal{B}}\sqrt{\hat{\rho}_{\mathcal{A}}}=\left[\gamma^{1/2}_{+}\ketbra{\phi_{+}}{\phi_{+}}+\gamma^{1/2}_{-}\ketbra{\phi_{-}}{\phi_{-}}\right]\left[l_{+}\ketbra{\chi_{+}}{\chi_{+}}+l_{-}\ketbra{\chi_{-}}{\chi_{-}}\right]\left[\gamma^{1/2}_{+}\ketbra{\phi_{+}}{\phi_{+}}+\gamma^{1/2}_{-}\ketbra{\phi_{-}}{\phi_{-}}\right].
    \label{eq:tracearg}
\end{equation}
Which ca be rewritten as
\begin{equation}
\begin{aligned}
\sqrt{\hat{\rho}_{\mathcal{A}}}\hat{\rho}_{\mathcal{B}}\sqrt{\hat{\rho}_{\mathcal{A}}}=&\left(\gamma_{+}l_{+}|\langle\phi_{+}|\chi_{+}\rangle|^{2}+\gamma_{+}l_{-}|\langle\phi_{+}|\chi_{-}\rangle|^{2}\right)\ketbra{\phi_{+}}{\phi_{+}}\\
&+\left(\gamma^{1/2}_{+}l_{+}\gamma^{1/2}_{-}\langle\phi_{+}\ketbra{\chi_{+}}{\chi_{+}}\phi_{+}\rangle+\gamma^{1/2}_{+}l_{-}\gamma^{1/2}_{-}\langle\phi_{+}\ketbra{\chi_{-}}{\chi_{-}}\phi_{-}\rangle\right)\ketbra{\phi_{+}}{\phi_{-}}\\
&+\left(\gamma^{1/2}_{-}l_{+}\gamma^{1/2}_{+}\langle\phi_{-}\ketbra{\chi_{+}}{\chi_{+}}\phi_{-}\rangle+\gamma^{1/2}_{-}l_{-}\gamma^{1/2}_{+}\langle\phi_{-}\ketbra{\chi_{-}}{\chi_{-}}\phi_{+}\rangle\right)\ketbra{\phi_{-}}{\phi_{+}}\\
&+\left(\gamma_{-}l_{+}|\langle\phi_{-}|\chi_{+}\rangle|^{2}+\gamma_{-}l_{-}|\langle\phi_{-}|\chi_{-}\rangle|^{2}\right)\ketbra{\phi_{-}}{\phi_{-}}.
\end{aligned}
\end{equation}
To continue, it is useful to define the remaining overlaps between the wavepackets
\begin{equation}
    \tau=\langle\psi_{1}|\psi_{1'}\rangle, \,\upsilon=\langle\psi_{1}|\psi_{2'}\rangle,\,
    \zeta=\langle\psi_{2}|\psi_{1'}\rangle,\,
    \omega=\langle\psi_{2}|\psi_{2'}\rangle
\end{equation}

Then using the eigenvectors and eigenvalues obtained in Eq~\eqref{eq:diagon1} and~\eqref{eq:diagon2} and the overlaps just defined we obtain
\begin{equation}
    \begin{aligned}
\sqrt{\hat{\rho}_{\mathcal{A}}}\hat{\rho}_{\mathcal{B}}\sqrt{\hat{\rho}_{\mathcal{A}}}=\frac{1}{8}&\left\{\left[\tau^{2}+\upsilon^{2}+\zeta^{2}+\omega^{2}+2(\tau\zeta+\upsilon\omega)\right]\ketbra{\phi_{+}}{\phi_{+}}\right.\\
&+\left[\tau^{2}+\upsilon^{2}-\zeta^{2}-\omega^{2}\right]\left[\ketbra{\phi_{+}}{\phi_{-}}+\ketbra{\phi_{-}}{\phi_{+}}\right]\\
&\left.\left[\tau^{2}+\upsilon^{2}+\zeta^{2}+\omega^{2}-2(\tau\zeta+\upsilon\omega)\right]\ketbra{\phi_{-}}{\phi_{-}}\right\}.\\
    \end{aligned}
\end{equation}
The next step is to find the eigenvalues of $\sqrt{\hat{\rho}_{\mathcal{A}}}\hat{\rho}_{\mathcal{B}}\sqrt{\hat{\rho}_{\mathcal{A}}}$, since $F(\hat{\rho}_{\mathcal{A}},\hat{\rho}_{\mathcal{B}})=\text{Tr}\left[\sqrt{\sqrt{\hat{\rho}_{\mathcal{A}}}\hat{\rho}_{\mathcal{B}}\sqrt{\hat{\rho}_{\mathcal{A}}}}\right]$ will be simply the sum of their square roots, $F(\hat{\rho}_{\mathcal{A}},\hat{\rho}_{\mathcal{B}})=\sqrt{r_+}+\sqrt{r_-}$, where $r_{\pm}$ are the eigenvalues.
After some calculations, we obtain
\begin{equation}
    r_{\pm}=\frac{1}{8}\left(\tau^{2}+\upsilon^{2}+\zeta^{2}+\omega^{2}\right)\pm\frac{1}{2}\sqrt{\frac{\left(\tau^{2}+\upsilon^{2}-\zeta^{2}-\omega^{2}\right)^{2}}{16}+\frac{1}{4}\left(\tau\zeta+\upsilon\omega\right)^{2}}.
\end{equation}
Consequently we get
\begin{equation}
\begin{aligned}
   F(\hat{\rho}_{\mathcal{A}},\hat{\rho}_{\mathcal{B}})&=\sqrt{\frac{1}{8}\left(\tau^{2}+\upsilon^{2}+\zeta^{2}+\omega^{2}\right)+\frac{1}{2}\sqrt{\frac{\left(\tau^{2}+\upsilon^{2}-\zeta^{2}-\omega^{2}\right)^{2}}{16}+\frac{1}{4}\left(\tau\zeta+\upsilon\omega\right)^{2}}}\\
   &+\sqrt{\frac{1}{8}\left(\tau^{2}+\upsilon^{2}+\zeta^{2}+\omega^{2}\right)-\frac{1}{2}\sqrt{\frac{\left(\tau^{2}+\upsilon^{2}-\zeta^{2}-\omega^{2}\right)^{2}}{16}+\frac{1}{4}\left(\tau\zeta+\upsilon\omega\right)^{2}}}.
   \label{fidunsquared}
   \end{aligned}
\end{equation}
Now, using the inequality in Eq~\eqref{eq:quantum-fid}, we can rewrite
\begin{equation}
    \xi_{QCB}\leq-\ln F^{2}(\hat{\rho}_{\mathcal{A}},\hat{\rho}_{\mathcal{B}}),
    \label{eq:fidbound}
\end{equation}
so we square the value in Eq~\eqref{fidunsquared} to obtain a form much simpler to handle
\begin{equation}
    F^{2}(\hat{\rho}_{\mathcal{A}},\hat{\rho}_{\mathcal{B}})=\frac{1}{4}\left(\tau^{2}+\upsilon^{2}+\zeta^{2}+\omega^{2}\right)+\frac{1}{2}\left|\tau\omega-\upsilon\zeta\right|.
    \label{eq:fidsquared}
\end{equation}

We explicitly show that Eq.~\eqref{eq:fidsquared} is invariant under permutations of the source labels in either configuration. Recalling the definitions of the overlaps, exchanging the labels of the sources in \(H_{\mathcal A}\), namely \(\psi_1\leftrightarrow\psi_2\), amounts to the transformation
\[
(\tau,\upsilon,\zeta,\omega)\longrightarrow
(\zeta,\omega,\tau,\upsilon).
\]
Under this permutation, the sum \(\tau^2+\upsilon^2+\zeta^2+\omega^2\) remains unchanged, while
\[
\tau\omega-\upsilon\zeta
\longrightarrow
\zeta\upsilon-\omega\tau
=-(\tau\omega-\upsilon\zeta).
\]
Similarly, exchanging the labels of the sources in \(H_{\mathcal B}\), namely \(\psi_{1'}\leftrightarrow\psi_{2'}\), gives
\[
(\tau,\upsilon,\zeta,\omega)\longrightarrow
(\upsilon,\tau,\omega,\zeta),
\]
which again leaves the sum of the squares unchanged while
\[
\tau\omega-\upsilon\zeta
\longrightarrow
\upsilon\zeta-\tau\omega
=-(\tau\omega-\upsilon\zeta).
\]
Finally, exchanging the labels in both configurations simultaneously gives
\[
(\tau,\upsilon,\zeta,\omega)\longrightarrow
(\omega,\zeta,\upsilon,\tau),
\]
under which both contributions in Eq.~\eqref{eq:fidsquared} remain unchanged. Therefore, since the second term enters through its absolute value, Eq.~\eqref{eq:fidsquared} is invariant under all possible permutations of the source labels in the two configurations.

For simplicity we now assume the wavepackets to be Gaussian, so we can rewrite the overlaps as
\begin{equation}
\begin{aligned}
    &\alpha=\exp\left\{-\frac{\Delta x^{2}}{8\sigma^{2}_{x}}-\frac{\Delta y^{2}}{8\sigma^{2}_{y}}\right\},\,\beta^{2}=\exp\left\{-\frac{\left(\Delta x+\epsilon-\lambda\right)^{2}}{8\sigma^{2}_{x}}-\frac{\left(\Delta y+\delta-\theta\right)^{2}}{8\sigma^{2}_{y}}\right\}\\
    &\tau^{2}=\exp\left\{-\frac{\epsilon^{2}}{8\sigma^{2}_{x}}-\frac{\delta^{2}}{8\sigma^{2}_{y}}\right\},\,\upsilon^{2}=\exp\left\{-\frac{(\Delta x-\lambda)^{2}}{8\sigma^{2}_{x}}-\frac{(\Delta y-\theta)^{2}}{8\sigma^{2}_{y}}\right\},\\
    &\zeta^{2}=\exp\left\{-\frac{(\Delta x+\epsilon)^{2}}{8\sigma^{2}_{x}}-\frac{(\Delta y+\delta)^{2}}{8\sigma^{2}_{y}}\right\},\,\omega^{2}=\exp\left\{-\frac{\lambda^{2}}{8\sigma^{2}_{x}}-\frac{\theta^{2}}{8\sigma^{2}_{y}}\right\}.
    \label{eq:overexplicit}
\end{aligned}
\end{equation}
\subsection*{Source correspondence}
Now we explicitly show how the positivity of the term in the absolute value in Eq.~\eqref{eq:fidsquared} is related to the choice of the source correspondence between the two hypotheses.
Since the two sources are identical, there is no physically preferred one-to-one correspondence between the sources in the two hypotheses. To consistently describe the small displacements between the two configurations, we therefore consider the correspondence that minimizes the total squared displacement between the paired
sources, weighted by the inverse spatial variances of the Gaussian wavepackets. We define
\begin{equation}
    D_{\min} =
    \min_{p\in S_2}
    \sum_{i=1}^{2}
    \left[
    \frac{(x_i-x'_{p(i)})^2}{\sigma_x^2}
    +
    \frac{(y_i-y'_{p(i)})^2}{\sigma_y^2}
    \right],
    \label{eq:Dmin}
\end{equation}
where $S_2$ contains the two possible permutations of the sources
in $H_B$.
First, we exploit the squared displacements associated with the two possible permutations of the sources in $H_{\mathcal{B}}$ as defined in Eq.~\eqref{eq:Dmin} obtaining the two quantities
\begin{align}
    \mathcal{D}_{\mathrm{dir}}
    &=
    \frac{\epsilon^2+\lambda^2}{\sigma_x^2}
    +\frac{\delta^2+\theta^2}{\sigma_y^2},
    \\
    \mathcal{D}_{\mathrm{ex}}
    &=
    \frac{(\Delta x-\lambda)^2+(\Delta x+\epsilon)^2}
         {\sigma_x^2}
    +
    \frac{(\Delta y-\theta)^2+(\Delta y+\delta)^2}
         {\sigma_y^2},
\end{align}
where $\mathcal{D}_{\mathrm{dir}}$ corresponds to the direct
correspondence, $\psi_1\leftrightarrow\psi_{1'}$ and
$\psi_2\leftrightarrow\psi_{2'}$, while
$\mathcal{D}_{\mathrm{ex}}$ corresponds to swapped
correspondence, $\psi_1\leftrightarrow\psi_{2'}$ and
$\psi_2\leftrightarrow\psi_{1'}$.

From the Gaussian overlaps in Eq.~\eqref{eq:overexplicit}, we obtain
\begin{equation}
    \tau\omega
    =\exp\left(-\frac{\mathcal{D}_{\mathrm{dir}}}{16}\right),
    \qquad
    \upsilon\zeta
    =\exp\left(-\frac{\mathcal{D}_{\mathrm{ex}}}{16}\right).
\end{equation}
Consequently, we can rewrite
\begin{equation}
    \tau\omega-\upsilon\zeta
    =
    \exp\left(-\frac{\mathcal{D}_{\mathrm{dir}}}{16}\right)
    \left[
    1-\exp\left(
    -\frac{\mathcal{D}_{\mathrm{ex}}
    -\mathcal{D}_{\mathrm{dir}}}{16}
    \right)
    \right].
\end{equation}

Using the definitions of $a$ and $b$ in Eq.~\eqref{eq:parameterchangesep}, we find
\begin{align}
    \mathcal{D}_{\mathrm{ex}}
    -\mathcal{D}_{\mathrm{dir}}
    =
   2 \left[
    \frac{\Delta x(\Delta x+a)}{\sigma_x^2}
    +
    \frac{\Delta y(\Delta y+b)}{\sigma_y^2}
    \right].
\end{align}
Therefore,
\begin{equation}
    \tau\omega-\upsilon\zeta\geq 0
    \quad\Longleftrightarrow\quad
    \mathcal{D}_{\mathrm{dir}}
    \leq\mathcal{D}_{\mathrm{ex}}.
\end{equation}

This means that the sign of the term in the absolute value is directly determined by which of the two possible source correspondences minimizes the total weighted squared displacement between the configurations. Since the sources are indistinguishable, for simplicity we adopt the convention of labeling the primed sources according to the configuration in which $\mathcal{D}_{\mathrm{dir}}\leq\mathcal{D}_{\mathrm{ex}}$,
ensuring that $\tau\omega-\upsilon\zeta\geq 0$. Under this
convention, the absolute value in the general fidelity expression can be removed, and Eq.~\eqref{eq:fidsquared} reduces to the expression used in the following small-displacement expansion.\\
\subsection*{Bounds in Eqs.~\eqref{eq:fidboun2D},~\eqref{eq:fid2dsamecent} and~\eqref{eq:quantumupperbound}}
We can now expand Eq.~\eqref{eq:fidsquared}
for small $\epsilon,\delta,\lambda,\theta$ obtaining
\begin{equation}
\begin{aligned}
    &\tau^{2}=1-\frac{\epsilon^{2}}{4\sigma^{2}_{x}}-\frac{\delta^{2}}{4\sigma^{2}_{x}},\\
    &\upsilon^{2}=\alpha^{2}\left[1+\frac{\Delta x}{2\sigma^{2}_{x}}\lambda+\frac{\Delta y}{2\sigma^{2}_{y}}\theta+\frac{\Delta x \Delta y}{4\sigma^{2}_{x}4\sigma^{2}_{y}}\lambda\theta+\frac{1}{2}\left(\frac{\Delta x^{2}}{4\sigma^{4}_{x}}-\frac{1}{2\sigma^{2}_{x}}\right)\lambda^{2}+\frac{1}{2}\left(\frac{\Delta y^{2}}{4\sigma^{4}_{y}}-\frac{1}{2\sigma^{2}_{y}}\right)\theta^{2}\right],\\
    &\zeta^{2}=\alpha^{2}\left[1-\frac{\Delta x}{2\sigma^{2}_{x}}\epsilon+\frac{\Delta y}{2\sigma^{2}_{y}}\delta+\frac{\Delta x \Delta y}{4\sigma^{2}_{x}4\sigma^{2}_{y}}\epsilon\delta+\frac{1}{2}\left(\frac{\Delta x^{2}}{4\sigma^{4}_{x}}-\frac{1}{2\sigma^{2}_{x}}\right)\epsilon^{2}+\frac{1}{2}\left(\frac{\Delta y^{2}}{4\sigma^{4}_{y}}-\frac{1}{2\sigma^{2}_{y}}\right)\delta^{2}\right],\\
    &\omega^{2}=1-\frac{\lambda^{2}}{4\sigma^{2}_{x}}-\frac{\theta^{2}}{4\sigma^{2}_{y}}.
    \label{eq:squaredoverlaps}
\end{aligned}
\end{equation}
Through some calculations we also get
\begin{equation}
    \begin{aligned}
    &\tau\omega=1-\frac{\epsilon^{2}+\lambda^{2}}{8\sigma^{2}_{x}}-\frac{\delta^{2}+\theta^{2}}{8\sigma^{2}_{y}}\\
    &\upsilon\zeta=\alpha^{2}\left[1+\left(\lambda-\epsilon\right)\frac{\Delta x}{4\sigma^{2}_{x}}+\left(\lambda-\epsilon\right)^{2}\frac{\Delta x^{2}}{32\sigma^{4}_{x}}+\left(\theta-\delta\right)\frac{\Delta y}{4\sigma^{2}_{y}}+\left(\theta-\delta\right)^{2}\frac{\Delta y^{2}}{32\sigma^{4}_{y}}\right.\\
    &\left.+\left(\lambda-\epsilon\right)\left(\theta-\delta\right)\frac{\Delta x\Delta y}{16\sigma^{2}_{x}\sigma^{2}_{y}}-\frac{\left(\lambda^{2}+\epsilon^{2}\right)}{8\sigma^{2}_{x}}-\frac{\left(\theta^{2}+\delta^{2}\right)}{8\sigma^{2}_{y}}\right].
    \end{aligned}
    \label{eq:overlapsprod}
\end{equation}
Substituting the quantities in Eq~\eqref{eq:squaredoverlaps} and~\eqref{eq:overlapsprod} in Eq~\eqref{eq:fidsquared}, and after some simplifications, we obtain the fidelity squared
\begin{equation}
    \begin{aligned}
        F^{2}(\hat{\rho}_{\mathcal{A}},\hat{\rho}_{\mathcal{B}})=&1-\frac{1}{8}\left[\frac{\epsilon^{2}+\lambda^{2}}{\sigma^{2}_{x}}+\frac{\delta^{2}+\theta^{2}}{\sigma^{2}_{y}}\right]+\frac{\alpha^{2}}{64}\left\{\left(\frac{\Delta x\epsilon}{\sigma^{2}_{x}}+\frac{\Delta y\delta}{\sigma^{2}_{y}}\right)^{2}+\left(\frac{\Delta x\lambda}{\sigma^{2}_{x}}+\frac{\Delta y\theta}{\sigma^{2}_{y}}\right)^{2}\right.\\
        &+\left.2\left[\frac{\Delta x^{2}}{\sigma^{4}_{x}}\epsilon\lambda+\frac{\Delta x \Delta y}{\sigma^{2}_{x}\sigma^{2}_{y}}\left(\epsilon\theta+\lambda\delta\right)+\frac{\Delta y^{2}}{\sigma^{4}_{y}}\theta\delta\right]\right\}\\
        =&1-\frac{1}{16}\left[\frac{a^{2}}{\sigma^{2}_{x}}+\frac{b^{2}}{\sigma^{2}_{y}}\right]-\frac{1}{16}\left[\frac{(2c)^{2}}{\sigma^{2}_{x}}+\frac{(2d)^{2}}{\sigma^{2}_{y}}\right]+\frac{\alpha^{2}}{64}\left[\Delta x\frac{2c}{\sigma^{2}_{x}}+\Delta y\frac{2d}{\sigma^{2}_{y}}\right]^{2},
    \end{aligned}
\end{equation}
and using Eq~\eqref{eq:fidbound}
\begin{equation}
    \xi_{QCB}\leq-\ln\left\{ 1-\frac{1}{16}\left[\frac{a^{2}}{\sigma^{2}_{x}}+\frac{b^{2}}{\sigma^{2}_{y}}\right]-\frac{1}{16}\left[\frac{(2c)^{2}}{\sigma^{2}_{x}}+\frac{(2d)^{2}}{\sigma^{2}_{y}}\right]
        +\frac{\alpha^{2}}{64}\left[\Delta x\frac{2c}{\sigma^{2}_{x}}+\Delta y\frac{2d}{\sigma^{2}_{y}}\right]^{2}\right\},
\end{equation}
and again we use the relationship $\ln(1+x)\simeq x$ to obtain
\begin{equation}
    \xi_{QCB}\leq \frac{1}{16}\left[\frac{a^{2}}{\sigma^{2}_{x}}+\frac{b^{2}}{\sigma^{2}_{y}}\right]+\frac{1}{16}\left[\frac{(2c)^{2}}{\sigma^{2}_{x}}+\frac{(2d)^{2}}{\sigma^{2}_{y}}\right]
        -\frac{\alpha^{2}}{64}\left[\Delta x\frac{2c}{\sigma^{2}_{x}}+\Delta y\frac{2d}{\sigma^{2}_{y}}\right]^{2}.
\end{equation}
Considering the 1-D case this expression reduces to

\begin{equation}
    \xi_{QCB}\leq \frac{a^{2}}{16\sigma^{2}_{x}}+\left[\frac{1}{16\sigma^{2}_{x}}-\frac{\alpha^{2}\Delta x^{2}}{64\sigma^{4}_{x}}\right](2c)^{2}
\end{equation}
\twocolumngrid
\bibliography{bibliography}
\end{document}